%% file: main.tex
\documentclass[twocolumn]{article}

\usepackage{PRIMEarxiv}

\usepackage[utf8]{inputenc} % allow utf-8 input
\usepackage[T1]{fontenc}    % use 8-bit T1 fonts
\usepackage[hidelinks]{hyperref}  % hyperlinks, without boxes as in the journal version
\usepackage{url}            % simple URL typesetting
\usepackage{booktabs}       % professional-quality tables
\usepackage{amsfonts}       % blackboard math symbols
\usepackage{nicefrac}       % compact symbols for 1/2, etc.
\usepackage{microtype}      % microtypography
\usepackage{fancyhdr}       % header
\usepackage{graphicx}       % graphics
\graphicspath{{media/}}     % organize your images and other figures under media/ folder
\usepackage{cite}
\usepackage{amsmath,amssymb,amsthm}
\usepackage{textcomp}
\usepackage{multirow}
\usepackage{siunitx}
\usepackage{xcolor}
\usepackage[capitalise,nameinlink]{cleveref}
\usepackage{eso-pic}
\Crefname{figure}{Fig.}{Figs.}
\newcommand{\micronsign}{{\fontencoding{TS1}\selectfont\char181}}  % The micro sign of the text font under pdfTeX and XeTeX alike
\DeclareSIPrefix{\micro}{\text{\micronsign}}{-6}
\definecolor{TODO}{rgb}{0.8,0,0}

\makeatletter
\def\bstctlcite{\@ifnextchar[{\@bstctlcite}{\@bstctlcite[@auxout]}}
\def\@bstctlcite[#1]#2{\@bsphack
  \@for\@citeb:=#2\do{%
    \edef\@citeb{\expandafter\@firstofone\@citeb}%
    \if@filesw\immediate\write\csname #1\endcsname{\string\citation{\@citeb}}\fi}%
  \@esphack}
\makeatother

\AtBeginDocument{\newgeometry{textwidth=7.16in, textheight=9.25in, top=0.85in, left=0.67in}}
\makeatletter
\g@addto@macro\@floatboxreset{\def\@tempa{table}\ifx\@captype\@tempa\fontsize{8}{9.5}\selectfont\fi}
\makeatother

\title{Aperture Versus Site Diversity in Optical Ground Segments for LEO Satellite Downlinks}

\author{
  David Fern\'andez Iglesias$^{1}$, Fernando Aguado-Agelet$^{1}$, Alejandro Camanzo Mari\~{n}o$^{1,2}$, \\
  \bfseries Manuel Diz-Folgar$^{1}$, Pablo Sueiro-Mart\'inez$^{1}$, Ignacio Gonzalez-Rua$^{1}$, \\
  \bfseries Lorena P\'erez-Eijo$^{1}$ and Davide Rusca$^{1,3}$ \\[6pt]
  \normalfont $^{1}$atlanTTic Research Center for Telecommunication Technologies, University of Vigo, 36310 Vigo, Spain \\
  $^{2}$Inster-Grupo Oes\'ia, Madrid, 28906, Spain \\
  $^{3}$Vigo Quantum Communication Center, University of Vigo, Vigo, E-36310, Spain \\[6pt]
  Corresponding author: David Fern\'andez Iglesias (\texttt{dav.fernandez@uvigo.gal})
}

\begin{document}
\bstctlcite{IEEEexample:BSTcontrol}
% Title, authors and abstract across both columns.
\twocolumn[
  \begin{@twocolumnfalse}
    \maketitle
    \vspace{-0.2in}
    \input{sections/abstract}
    \vspace{0.2in}
  \end{@twocolumnfalse}
]
\thispagestyle{plain}
% IEEE notice for preprints of submitted articles, at the foot of the first page across both columns:
% drawn over the text area, whose space two empty bottom floats keep free in each column.
\AddToShipoutPictureFG*{\AtTextLowerLeft{\parbox[b]{\textwidth}{\footnotesize
  \rule{0.2\textwidth}{0.4pt}\\[2pt]
  This work has been submitted to the IEEE for possible publication. Copyright may be transferred
  without notice, after which this version may no longer be accessible.}}}
\begin{figure}[b]\rule{0pt}{10pt}\end{figure}
\begin{figure}[b]\rule{0pt}{10pt}\end{figure}

\input{sections/introduction}
\input{sections/related_work}

\input{sections/system_model}
\input{sections/selection}
\input{sections/results}
\input{sections/discussion}
\input{sections/conclusion}

\appendix
\input{sections/appendix}

\section*{Acknowledgments}
This work was supported by the European Union through the Connecting Europe Facility (CEF Digital) programme under the project Iberian Quantum Communication Infrastructure (IberianQCI, Grant Agreement No.~101249593) and by the Galician Regional Government under project ED431C 2026/51 GRC. D.~R. acknowledges the Ram\'on y Cajal Grant RYC2024-050943-I, funded by MICIU/AEI/10.13039/501100011033 and by the European Social Fund Plus (ESF+).

This research made use of data and/or services provided by the International
Astronomical Union Centre for the Protection of the Dark and Quiet Sky (IAU CPS)
SatHub. The development of SatChecker has been supported by the National Science
Foundation (NSF) under grant numbers: AST 2332735 and AST 2332736. SatChecker is
hosted at the NSF NOIRLab. Any opinions, findings, and conclusions or
recommendations expressed in this material are those of the author(s) and do not
necessarily reflect the views of the NSF, IAU, NSF NOIRLab, SKAO, ESO, or any host
or member institution of the IAU CPS. Historical orbital elements were also
obtained from the Satellite Database of the Space Geodesy group at ETH Zurich.
Weather data and terrain altitudes were obtained through Open-Meteo under the
CC BY 4.0 licence; the UK Met Office forecasts are provided under the CC BY-SA 4.0
licence, and the GFS forecasts by NOAA NCEP. The grid altitudes were produced
using Copernicus WorldDEM\texttrademark-90 \textcopyright{} DLR e.V. 2010-2014 and
\textcopyright{} Airbus Defence and Space GmbH 2014-2018 provided under COPERNICUS
by the European Union and ESA; all rights reserved.
% source: SatChecker requested acknowledgement, satchecker.readthedocs.io/en/stable/acknowledgements.html (verbatim);
% ETH satdb.ethz.ch/about; Open-Meteo licence open-meteo.com/en/licence (CC BY 4.0) and docs/ukmo-api (UKMO CC BY-SA 4.0);
% Copernicus DEM GLO-90 licence (ESA, 21/02/2025), Art. 6(b) notice for adapted data (verbatim). Checked 2026-12-01.

The authors used Claude (Anthropic), through Claude Code, throughout this work:
to draft and revise the text of all sections from the authors' analyses and
decisions, to develop parts of the simulation software and the figure scripts,
and to search the literature and check the references and the numerical values
reported. All AI-generated content was reviewed and verified by the authors
against the cited sources and the simulation outputs, and the authors take full
responsibility for the content of this article.

%Bibliography
\bibliographystyle{IEEEtran}
\bibliography{references}

\end{document}

%% file: sections/abstract.tex
\begin{abstract}
Clouds block optical downlinks from low Earth orbit (LEO), so a ground segment relies on a large optical ground station (OGS) at a good site or on site diversity among many small stations.
We ask how many \SI{0.28}{m} portable OGS (POGS) match the annual volume of a \SI{1}{m} OGS at an observatory; the answer is governed by the link margin of the small aperture at long slant range.
We compare six Iberian observatories with networks of up to ten POGS selected among 1068 cells of a \SI{25}{km} grid, for four LEO satellites at \SI{125}{Mbit/s} and \SI{1550}{nm}, with per-sample link budgets, hourly weather-model clouds and exact scheduling.
The \SI{1}{m} aperture closes the link at every elevation, losing mainly to clouds; the \SI{0.28}{m} aperture loses the low-elevation part of passes, more so at higher orbits, and diversity compensates for clouds but hardly for range.
With this terminal, two to five POGS match each observatory for the International Space Station (ISS) and SkySat-C1, ten no longer suffice for Flying Laptop, and for Sentinel-1A not even a POGS in every cell suffices.
With \SI{3}{dB} more margin on every station, which removing the transmitter pointing bias would provide, one to four POGS suffice for all four orbits.
The results for the ISS, SkySat-C1 and Sentinel-1A hold across twelve robustness studies (weather model, clouds, haze, year), and that for Flying Laptop in all but one.
\end{abstract}
% source (abstract): configs/model.yml (apertures 1.0 m and 0.279 m; 125e6 bit/s OOK at 1550e-9 m; tx_pointing_bias_rad 500e-6 = 3.01 dB); configs/studies/iberia_2024_ukmo.yml (2024, four satellites, size 10); results/iberia_2024_ukmo/tables/iberia_25km/annual_iss.csv (1068 rows)

\keywords{Free-space optical communications \and ground station selection \and link budget \and LEO satellite downlink \and optical ground stations \and site diversity}

%% file: sections/introduction.tex
\section{Introduction}
\label{sec:introduction}

Optical downlinks offer low-Earth-orbit (LEO) satellites high data rates with compact terminals~\cite{Giggenbach2023}.
Their main weakness lies in the atmosphere: clouds block propagation at optical wavelengths~\cite{ITU2015P1621}, so a single optical ground station (OGS) is unavailable for a large fraction of the passes, and turbulence-induced fading, which grows towards low elevations, further limits the part of each pass in which the link closes~\cite{Giggenbach2008,Moll2022,Giggenbach2023}.
The standard remedy is site diversity: several stations far enough apart that at least one of them is likely to see a clear sky~\cite{Fuchs2015,Rattenbury2025}.

Two ground-segment strategies follow.
The first places a few large OGS, with apertures of the order of \SI{1}{m}, at astronomical observatories, sites with infrastructure and, for optical astronomy, clear skies; the European Space Agency (ESA) \SI{1}{m} OGS at the Teide Observatory is the main precedent~\cite{Alonso2004}.
The second deploys many small, low-cost stations built around commercial telescopes: transportable stations of a few tens of centimetres exist~\cite{Pettersson2019}, and compact space terminals already deliver downlinks of \SI{100}{Mbit/s}~\cite{Rodiger2025}.
The two strategies act on different losses.
A large aperture buys link margin against the free-space loss and the fading that grow with the slant range at low elevation, whereas diversity counters clouds but hardly range, and the satellite can serve only one station at a time.
Since the slant range at a given elevation grows with the orbital altitude, the balance between aperture and diversity should depend on the orbit, and which strategy downlinks more data in a year is not obvious.

We address this question for the Iberian Peninsula, a region that hosts several professional observatories and in which, to our knowledge, no network of optical ground stations for LEO data downlinks has been dimensioned; European studies include some of its sites~\cite{Fuchs2015,Rotherham2024}.
We ask how many \SI{0.28}{m} portable OGS (POGS) are needed to match the annual volume of a single \SI{1}{m} OGS at an observatory, and how this number depends on the orbit.
% source: configs/model.yml (large_aperture rx_optics_diameter_m: 1.0; small_aperture rx_optics_diameter_m: 0.279)
A POGS is a compact deployable terminal built around a commercial telescope; here each POGS occupies one fixed site for the whole year, so a network of $k$ POGS is a set of $k$ sites, and portability itself is not modelled.
We compare one observatory with $k$ POGS because $k$ measures how much site diversity makes up for the aperture at a good site; a ground segment of several observatories would add diversity to the large-aperture side as well and is outside our scope.
Both classes use the same detector and receive the same satellite terminal at a fixed rate, so only the telescope differs between them.
Matching the annual volume does not make the two architectures equivalent, and their cost is not compared.

Station selection to maximise the downlinked volume is not new~\cite{Capelle2019,Lyu2025,Eddy2025}, and a large OGS has been compared with networks of smaller stations~\cite{Rotherham2024}, but not with networks selected over a dense grid of candidate sites (\cref{sec:related}).
Our contributions are the following.
\begin{enumerate}
  \item An annual-volume comparison of \SI{1}{m} OGS at six Iberian observatories with networks of up to ten \SI{0.28}{m} POGS selected among the 1068 cells of a \SI{25}{km} grid, for four LEO satellites, with a link budget evaluated on every \SI{1}{s} sample and hourly clouds from operational numerical weather prediction (NWP) models.
  % source: configs/catalog.yml (observatories: 6 sites; iberia_25km spacing_km: 25); results/iberia_2024_ukmo/tables/iberia_25km/annual_iss.csv (1068 rows); configs/studies/iberia_2024_ukmo.yml (selection size: 10, four satellites, weather_model ukmo_global_deterministic_10km); configs/model.yml (settings.time_resolution_hz 1)
  \item The mechanism behind the answer and its dependence on link margin: the small aperture loses the long-range, low-elevation part of the passes, which diversity cannot recover, so the number of POGS needed grows with the orbital altitude; with the reference terminal the frontier, the lowest orbit for which ten POGS no longer match every observatory, is that of Flying Laptop, and \SI{3}{dB} more margin moves it beyond the highest orbit studied.
  % source: configs/studies/iberia_2024_ukmo_margin{3,6}db.yml (tx_power_dbm 33 and 36)
  \item A robustness analysis over twelve studies (weather model, cloud treatment, haze layer and year, with the transfer of the 2024 networks to 2023), and a station selection whose optimality gap is measured against an exhaustive search of all pairs and bounded by the whole grid.
\end{enumerate}

The rest of the paper is organised as follows.
\Cref{sec:related} reviews related work.
\Cref{sec:model} describes the scenario, the link budget, the weather data and the robustness and margin studies.
\Cref{sec:selection} formulates the network volume and the station selection.
\Cref{sec:results} presents the results, \cref{sec:discussion} discusses their generality and the limitations of the study, and \cref{sec:conclusion} concludes the paper.

%% file: sections/related_work.tex
\section{Related Work}
\label{sec:related}

\begin{table*}[!t]
  \centering
  \footnotesize
  \caption{Comparison with prior work (n/r: not reported in the sources reviewed)}
  \label{tab:prior-work}
  % source: docs/references/state_of_the_art.md (contents of every prior-work row);
  % Birch2023: arXiv:2211.09248 abstract (cloud cover from five satellites; eight stations in Australia and New Zealand);
  % Polnik2021: accepted manuscript, strathprints.strath.ac.uk/76060 (Sec. III-A and V-B: one satellite, UK stations, official forecasts and observations from OpenWeatherMap, Sep. 2019 to Mar. 2020)
  \begin{tabular}{@{}>{\raggedright\arraybackslash}p{1.2cm}
                  >{\raggedright\arraybackslash}p{5.6cm}
                  >{\raggedright\arraybackslash}p{4.8cm}
                  >{\raggedright\arraybackslash}p{4.8cm}@{}}
    \toprule
    Work & Metric and link model & Cloud data & Stations and region \\
    \midrule
    \cite{Fuchs2015} & Network availability (cloud-free samples), no link budget; geostationary (GEO) feeder link & MSG cloud mask, \SI{3}{km}, \SI{15}{min}, 5~yr & 66 candidate sites; Germany, Europe, intercontinental \\
    \cite{Rattenbury2025} & Network availability (cloud-free line of sight) & Satellite cloud data & Existing and planned networks, \SIrange{0.25}{0.8}{m}; Germany, Australasia \\
    \cite{Birch2023} & Availability, outage and capacity & Satellite cloud cover (five satellites) & 8 stations; Australia and New Zealand \\
    \cite{Knopp2025} & Availability and capacity; link budget, adaptive rate & All-sky camera, 2~yr & 1 site; Almer\'{\i}a (Spain) \\
    \cite{Fuchs2017} & LEO throughput with onboard memory, Sun blinding and turbulence & 5~yr of cloud data & n/r \\
    \cite{Capelle2019} & Transferred data, download assignment by dynamic programming & ERA-Interim reanalysis cloud cover, 20~yr & 11 or 16 candidate locations \\
    \cite{Lyu2025} & Throughput with integrated scheduling, LEO and GEO satellites & Synthetic availability probabilities & 25--75 synthetic candidate sites \\
    \cite{Eddy2025} & Downlinked data, non-overlapping contacts; radio frequency & None & $>$91 locations \\
    \cite{Rotherham2024} & Availability and data throughput of one large OGS and of networks adding smaller stations & MSG cloud mask, \SI{3}{km}, \SI{15}{min}, 1~yr & Tenerife plus up to 6 pre-selected sites; Europe \\
    \cite{Polnik2021} & Key delivery scheduled under forecast uncertainty & Forecasts and observations (OpenWeatherMap), 6~months & Fixed network; United Kingdom \\
    \midrule
    This work & Annual volume; per-sample link budget, \SI{1}{m} vs \SI{0.28}{m} & Hourly NWP (UKMO, GFS; \cref{sec:model-weather}), 2~yr & 6 observatories, 1068 cells; Iberia \\
    \bottomrule
  \end{tabular}
\end{table*}
% Capelle2019 cloud data: Capelle et al. 2019 (docs/references), Sec. 4.2.1: ERA-Interim cloud cover 1990-2010, networks of 11 and 16 possible locations.

\Cref{tab:prior-work} summarises the closest works.
To our knowledge, only Rotherham~et~al. compare a large OGS with networks of smaller stations, at a few pre-selected European sites~\cite{Rotherham2024}; none selects such networks or traces the comparison to the link margin.

\subsection{Site Diversity and Cloud Availability}
\label{sec:related-diversity}
Most studies of optical ground networks measure availability, the probability that at least one station has a cloud-free line of sight, rather than downlinked volume.
Fuchs and Moll derived the reference European site-diversity results from five years of the Meteosat Second Generation (MSG) cloud mask~\cite{Fuchs2015}; network availability saturates as stations are added, and they report a single-site availability of \SI{54.7}{\percent} at Calar Alto, one of our observatories.
% source: docs/references/state_of_the_art.md (Fuchs & Moll 2015: Calar Alto 54.7 %)
Rattenbury~et~al. reported the availability of the German and Australasian networks~\cite{Rattenbury2025}, and Birch~et~al. estimated the capacity of a spatially correlated Australasian network~\cite{Birch2023}.
Cloud cover remains correlated over a few hundred kilometres~\cite{CCSDS2024}, which a network spread over the peninsula, roughly \SI{1000}{km} across, can exceed.
Within the peninsula, Knopp~et~al. assessed a single site, the Plataforma Solar de Almer\'{\i}a, with all-sky camera images and a link budget with adaptive rate~\cite{Knopp2025}.

In \cref{tab:prior-work}, the availability and dimensioning studies take their clouds from satellite or all-sky camera observations, reanalysis records or availability probabilities.
Weather forecasts appear in the scheduling of fixed networks: Polnik~et~al. schedule the downlinks of one satellite to stations in the United Kingdom with official medium-range forecasts obtained from a web service~\cite{Polnik2021}.
We found no station-selection or network-dimensioning study that takes its clouds from the fields of an operational NWP model, as we do.
The closest work, by Quatresooz~et~al., compared a year of cloud and turbulence
measurements at a Belgian site with simulations of the Weather Research and
Forecasting (WRF) model, and found such simulations useful for assessing optical
satellite links at a given location~\cite{Quatresooz2026}.
% source: Quatresooz2026 abstract (Applied Optics 65(19) H136): "measurements of cloud cover and optical turbulence collected
% in Louvain-la-Neuve, Belgium, from August 2024 to July 2025 (1 year). The measurements are compared
% with estimations from the Weather Research and Forecasting (WRF) software, highlighting the interest of numerical weather
% prediction simulations to derive accurate statistics for assessing the viability of FSOC at a given location".
Gridded cloud fields have known limits: neither a model cell nor a satellite pixel represents a mountain top with clouds below it, which is why Fuchs and Moll excluded the summit sites of Iza\~{n}a and La Palma from their network analysis~\cite{Fuchs2015}; this and the other limits of NWP clouds are discussed in \cref{sec:model-weather}.

\subsection{Ground Station Network Selection}
\label{sec:related-selection}
Optical station selection has been posed as a trade-off between availability and cost: del Portillo~et~al. computed Pareto-optimal networks in availability, latency and cost~\cite{delPortillo2017}.
A second family maximises the downloaded data.
The ESA ONUBLA tool estimates the throughput of optical networks with onboard memory, Sun blinding and turbulence~\cite{Fuchs2017}; Capelle~et~al. select optical stations to maximise the data transferred from an LEO satellite and assign downloads to visibility windows by dynamic programming~\cite{Capelle2019}; Lyu~et~al. integrate downlink scheduling into optical site selection~\cite{Lyu2025}; and, for radio-frequency stations, Eddy~et~al. maximise the downlinked data with non-overlapping contacts~\cite{Eddy2025}, of which our scheduling constraint is the single-satellite case.
These works choose among at most about a hundred sites, where enumeration or exact methods remain feasible.
Our 1068 cells admit too many networks of ten stations for exact methods, so
heuristics are required, and the greedy guarantee for monotone submodular
functions~\cite{Nemhauser1978} does not apply to our objective
(\cref{sec:selection-complexity}).
% source: results/iberia_2024_ukmo/tables/iberia_25km/annual_iss.csv (1068 cells); C(1068,10) = 5.10e23, computed

\subsection{Pass Scheduling under Clouds}
\label{sec:related-scheduling}
With one satellite, one station at a time and whole passes, selecting the passes to downlink is weighted interval scheduling, solvable exactly in polynomial time~\cite{Kolen2007}.
In a dense network it resolves the overlaps between stations explicitly, whereas availability and capacity studies usually credit the best visible station~\cite{Fuchs2015,delPortillo2017}.
Dimensioning studies usually assume clouds known in advance~\cite{Fuchs2015,delPortillo2017,Capelle2019,Lyu2025}, while operational schedulers face the uncertainty of cloud forecasts~\cite{Polnik2021}.
We follow the dimensioning practice (\cref{sec:selection-volume}).

%% file: sections/system_model.tex
\section{Scenario and System Model}
\label{sec:model}

The base study covers 2024 (1~January to 31~December, UTC) and the optical
downlink of four LEO satellites to a \SI{1}{m} OGS at each of six observatories
and to POGS on a dense grid of candidate cells. Every sample of every pass
receives a link budget weighted by the hourly cloud cover of the station.
% source: configs/studies/iberia_2024_ukmo.yml (period, satellites, sites)

\subsection{Ground Stations}
\label{sec:model-stations}

\begin{figure}[!t]
  \centering
  \includegraphics[width=\columnwidth]{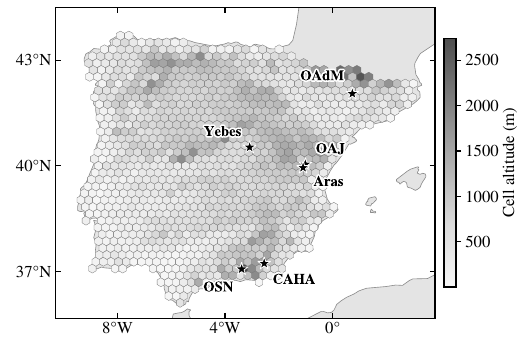}
  \caption{Observatory OGS (stars) and the 1068 candidate POGS cells
    (hexagons of the \SI{25}{km} grid, coloured by terrain altitude).}
  \label{fig:scenario}
\end{figure}

\emph{Observatory OGS.} We place a hypothetical \SI{1}{m} communication
telescope at the published coordinates and altitude of each of six Iberian
astronomical observatories (\cref{fig:scenario}), abbreviated as in the figures: Sierra Nevada (OSN,
\SI{2896}{m}), Calar Alto (CAHA, \SI{2168}{m}), Javalambre (OAJ, \SI{1957}{m}),
Montsec (OAdM, \SI{1570}{m}), Aras de los Olmos (Aras, \SI{1280}{m}) and Yebes
(\SI{980}{m}), the only radio observatory among them. All six are taken as
potential OGS sites because they already offer access, power and staff.
% source: configs/catalog.yml, sites.observatories (alt in m; gs_type large_aperture); docs/paper/scripts/style.py (SHORT_NAMES)

\emph{POGS and grid.} Each POGS has the \SI{0.279}{m} aperture of the
11-inch commercial telescope available to the authors (Celestron EdgeHD~11),
within the \SIrange{20}{50}{cm} range of the commercial telescopes of the ESA
portable station design~\cite{Pettersson2019}. A \SI{0.28}{m} receiver at
\SI{125}{Mbit/s} goes a step beyond the closest demonstration,
\SI{100}{Mbit/s} from the OSIRIS4CubeSat terminal to a \SI{0.6}{m}
station~\cite{Rodiger2025}. The reference budget includes the
\SI{3.01}{dB} static pointing loss that models the offset observed with
OSIRISv1 and a fading margin above the
measurements at low elevation (\cref{sec:model-link}); the margin studies
(\cref{sec:model-variants}) show how the results change with a better budget
or, to first order, with a larger POGS (\cref{sec:discussion-mechanism}).
% source: configs/model.yml (ground_optics.small_aperture: Celestron EdgeHD 11 specification, 279.4 mm aperture);
% Riesing 2018, MIT DSpace record 1721.1/119269 abstract: "The ground station has a 28 cm aperture".
% source: Rodiger2025 (Aerospace 12(8), 655, full text from elib.dlr.de/215483): "maximum data rate of the terminal of
% 100 Mbps"; link budget with "DLR's OGS", primary mirror radius 30 cm (G_R = 120.61 dB); 1.17 GB in one 116 s connection.
The candidate sites of the POGS are the nodes of a
hexagonal lattice in which every node lies \SI{25}{km} from its six neighbours,
restricted to mainland Spain and Portugal. The spacing is a compromise
between resolution and computation: it exceeds the grids of both weather models
(\cref{sec:model-weather}), so that every cell takes its own weather, and the
annual volume of a POGS differs from that of a neighbouring cell by a median of
about \SI{2}{\percent}, whereas a \SI{10}{km} lattice would multiply the cells,
and the computation, by about six.
% source: src/link_budget/sites/grids.py (grid_points); configs/catalog.yml, sites.iberia_25km.grid (spacing_km 25, origin [40.0, -4.0], region)
% source (spacing): Open-Meteo historical-forecast API at 40.0 N, 4.0 W returns the grid point 40.0065 N, 3.9844 W for
% gfs_global (0.117 deg in longitude) and 40.0313 N, 3.9375 W for ukmo_global_deterministic_10km (0.094 x 0.141 deg); the
% cloud_cover series of the first 300 grid cells are all distinct with both models (data/weather/2024-01-01_2024-12-31).
% Neighbouring cells (5-30 km apart, 3048 pairs) in results/iberia_2024_ukmo/tables/iberia_25km/annual_<sat>.csv (real):
% median |V_j/V_i - 1| 2.4, 2.1, 2.5, 2.4 % (ISS, SkySat-C1, Flying Laptop, Sentinel-1A); best cell above its best
% neighbour by 0.4, 1.9, 1.1, 0.9 %. A 10 km lattice: (25/10)^2 = 6.25 times the nodes.
Each node takes its altitude from the Copernicus GLO-90 digital elevation
model~\cite{CopernicusDEM}, obtained through the Open-Meteo API~\cite{Zippenfenig2024}, and nodes at sea are discarded, which
leaves 1068 land cells between \ang{36.1}\,N and \ang{43.7}\,N, with altitudes
from \SI{1}{m} to \SI{2739}{m} (mean \SI{642}{m}).
% source: data/grids/iberia_25km_9496ce0c5d55.json (1068 sites, sea_points_dropped 292, altitude_source Copernicus DEM GLO-90 (Open-Meteo); lat 36.1058-43.6995, alt min 1.0, max 2739.0, mean 641.9)
Every cell is a candidate site for one POGS. \Cref{fig:scenario} shows both
sets of stations.

The Balearic and Canary Islands are left out, so that the domain is the
contiguous peninsula with its own observatories. Networks that reach the Canary
cells could be compared fairly only with a set of observatories that includes
the only \SI{1}{m} OGS in Spain, that of the Teide Observatory
(\SI{2393}{m})~\cite{Alonso2004}, where the cloud data are not robust: the two weather models differ there by
\num{14.5}~percentage points of mean clear fraction, against 3 to 6 at the six
peninsular observatories (\cref{fig:domain}), and satellite cloud masks
misrepresent the site (\cref{sec:related-diversity}). The domain matters for
the results. With the Balearic cells the volume of ten POGS rises by
\SIrange{1.6}{4.5}{\percent} with either weather model, and the frontier of
\cref{sec:results-networks} does not move. With both archipelagos it rises by
\SIrange{17}{32}{\percent}: four to eight POGS with UKMO, and three or four with
GFS, then match every observatory for Flying Laptop, the Teide Observatory
included, and the frontier moves to Sentinel-1A. The frontier reported below is
therefore that of the peninsula.

\subsection{Satellites and Passes}
\label{sec:model-satellites}

The four satellites of \cref{tab:satellites} span the LEO band from the
inclined orbit of the International Space Station (ISS) to a sun-synchronous orbit near \SI{700}{km}.
They supply only the orbital geometry; all carry the same generic terminal
(\cref{sec:model-link}), based on the OSIRISv1 terminal of Flying
Laptop~\cite{Giggenbach2023,Moll2022}.
% source: configs/catalog.yml, satellites (NORAD ids; no per-satellite terminal parameters); README.md line 33 (IAU CPS SatChecker and ETH Zurich)
The orbits are propagated with SGP4~\cite{Vallado2006}, through the Skyfield
library, from historical two-line elements of each year taken from the archives
of the IAU CPS SatChecker and of ETH Zurich, one per day, with an epoch within
\SI{3}{days} of every sample.
% source: data/orbital/<norad>/2024-01-01_2024-12-31.metadata.json (worst_nearest_epoch_age_days 2.03, 2.42, 2.50, 2.51); 2023-01-01_2023-12-31.metadata.json (1.22, 1.37, 1.41, 1.53)
% source: src/link_budget/orbits/propagation.py (SGP4 via Skyfield, wgs84.latlon(elevation_m=alt))

A pass is a contact above an elevation mask of \ang{10}, sampled at \SI{1}{Hz}.
The mask bounds the domain of the turbulence model. The point-receiver Rytov
variance $\sigma_\mathrm{R}^2$ of that model~\eqref{eq:scintillation} leaves the
weak-fluctuation regime, $\sigma_\mathrm{R}^2<1$~\cite{Andrews2005}, below
about \ang{12} even without wind. Measured received-power statistics
nevertheless stay close to lognormal at low elevation~\cite{Giggenbach2023},
but the scintillation of the OSIRISv1 downlinks suggests the onset of
saturation below about \ang{10}~\cite{Moll2022}, a regime that the lognormal
fade model does not describe. We therefore set the mask at \ang{10}, the lowest
elevation at which the model is checked against measurements
(\cref{sec:model-link}).
% source: sigma_R^2 = 1.386 at 10 deg with v10 = 0 (sec:model-link) scales as sin^(-11/6): equal to 1 at
% asin(sin(10 deg) x 1.386^(6/11)) = 12.0 deg. Moll et al. 2022 (preprint elib.dlr.de/191905), Sec. 5.1: "PSI is maximum
% around 2-4 deg elevation"; "Reason might be start of saturation at very low elevations, e.g. below 10 deg"; Sec. 6:
% "Saturation of scintillation can be observed at low elevations but this needs to be confirmed with further measurements".
% Giggenbach 2023 (author manuscript elib.dlr.de/197438), Sec. IV.D: "Assuming lognormal-like power distribution (which is
% confirmed even at low elevation angles by according measurements [31])", [31] Giggenbach & Moll, ICSOS 2017.
The first \SI{20}{s} of each pass are lost to acquisition, about the time reported for
the TeraByte InfraRed Delivery (TBIRD) mission~\cite{Riesing2023}, and samples closer than \ang{10} to the Sun are
excluded, as at the \SI{1}{m} telescope of the Optical Communications
Telescope Laboratory (OCTL) of the Jet Propulsion Laboratory~\cite{Wilson2006}.
% source: Wilson et al. 2006 (amostech.com/TechnicalPapers/2006/Lasers/Wilson.pdf), abstract: the OCTL 1 m "telescope tracks
% targets as close as 10-degrees to the sun".
% source: configs/model.yml (mission_logic.min_elevation_deg 10, settings.time_resolution_hz 1, link.acquisition_time_s 20.0, receiver.background.sun_exclusion_deg 10.0)

\begin{table}[!t]
  \centering
  \caption{Satellites, orbits in 2024 and passes above the \ang{10} mask per station and year}
  \label{tab:satellites}
  \setlength{\tabcolsep}{3pt}
  \begin{tabular}{@{}lcccccc@{}}
    \toprule
    & & $h$ & LTAN & \multicolumn{2}{c}{Passes per year} & $\bar{T}$ \\
    \cmidrule(lr){5-6}
    Satellite & Incl. & (\si{km}) & (\si{h}) & Observ. & Grid & (\si{s}) \\
    \midrule
    ISS           & \ang{51.6}       & 412--421 & all       & 1664--2180 & 1581--2209 & 310 \\
    SkySat-C1     & \ang{97.1}       & 472--478 & 21.1--22.0 & 1082--1171 & 1074--1227 & 333 \\
    Flying Laptop & \ang{97.4}       & 575--585 & 5.1--6.1   & 1221--1322 & 1205--1364 & 389 \\
    Sentinel-1A   & \ang{98.2}       & 696      & 18.0       & 1342--1464 & 1312--1525 & 446 \\
    \bottomrule
  \end{tabular}
  % source: orbit, h and LTAN: results/iberia_2024_ukmo/tables/orbits.csv (link_budget orbits; inclination 51.64,
  % 97.06, 97.39, 98.18 deg; h 411.5-421.2, 472.3-478.5, 575.3-585.4, 695.7-695.8 km; LTAN ISS all hours (span
  % 23.9 h), SkySat-C1 21.10-21.95 h, Flying Laptop 5.06-6.11 h, Sentinel-1A 18.02 h)
  % source: passes (rows of the per-pass volume files, min-max over 6 observatories and 1068 cells) and mean duration (310.4, 333.2, 389.1, 446.0 s): results/iberia_2024_ukmo/runs/<sat>/{observatories,iberia_25km}/capacity/*_pass_volumes.parquet
  \par\smallskip
  \parbox{\columnwidth}{\footnotesize $h$: range over 2024 of the mean altitude of the element
    sets. LTAN: local time of the ascending node with respect to the mean Sun
    over 2024; the three sun-synchronous orbits keep it, that of the ISS sweeps
    every hour. Passes: range over the six observatories and over the 1068 cells.
    $\bar{T}$: mean pass duration above the mask over the grid.}
\end{table}

\subsection{Link Budget}
\label{sec:model-link}

The link budget follows the simplified on-off keying (OOK) methodology of Giggenbach
et~al.~\cite{Giggenbach2023}, evaluated for every \SI{1}{s} sample
instead of per elevation for a reference pass; \cref{tab:link-parameters} lists
its parameters. The transmitter is a Gaussian beam of full-angle full width at half maximum (FWHM) $\theta$
with the power and divergence of the OSIRISv1 example
of~\cite[Tab.~V]{Giggenbach2023}.
% source: configs/model.yml, transmitter (tx_power_dbm 30.0, tx_internal_loss_db 1.0, tx_divergence_fwhm_rad 1e-3)
In decibels, with every loss as a non-positive value, the mean clear-sky power
at the detector is
\begin{equation}
  P_\mathrm{R} = P_\mathrm{T} + L_\mathrm{T} + G_\mathrm{T} + L_\mathrm{fs}
  + G_\mathrm{R} + 10\log_{10}\eta_\mathrm{R} + L_\mathrm{p} + L_\mathrm{c} + L_\mathrm{e},
  \label{eq:received-power}
\end{equation}
with transmit gain $G_\mathrm{T}$~\cite[Eq.~10]{Giggenbach2023}, free-space
loss $L_\mathrm{fs} = 20\log_{10}[\lambda/(4\pi d)]$ over the slant range $d$
of the sample,
$G_\mathrm{R} = 10\log_{10}[(\pi D/\lambda)^2(1-\rho^2)]$ for an aperture of
diameter $D$ and obscuration ratio $\rho$, and optics transmission
$\eta_\mathrm{R}$.
% source: src/link_budget/link/budget.py (evaluate, _calculate_static_parameters); src/link_budget/link/terminals/transmitter.py (gain_db)
The transmitter part of the pointing loss $L_\mathrm{p}$ models the
quasi-static offset observed in the OSIRISv1 downlinks~\cite{Giggenbach2023} as
a constant bias of $\theta/2$ without jitter, a fixed loss of \SI{3.01}{dB} on
every sample of both classes that causes no fading; the margin studies of
\cref{sec:model-variants} test it. With this bias, the divergence of
\SI{1}{mrad} lies within \SI{0.3}{dB} of the best one, so a narrower beam pays
off only together with finer pointing.
% source: Gaussian far field of src/link_budget/link/terminals/transmitter.py: G_T = 10 log10(16 ln2 / theta^2), static loss (10/ln10) 4 ln2 b^2/theta^2; with b = 500 urad the optimum is theta = 2 sqrt(ln2) b = 0.833 mrad, a net gain of +0.26 dB over theta = 1 mrad (theta = 0.5 mrad would lose 12.04 dB to the bias)
% source: configs/model.yml (tx_pointing_bias_rad 500e-6, tx_pointing_error_radial_rms_rad 0.0); src/link_budget/link/terminals/transmitter.py (mean_pointing_loss_db = 3.0103 dB, computed)
The capture loss $L_\mathrm{c}$ is the part of the short-exposure turbulent
image centred on the detector that misses it, and the ground tracking
error~\cite{Pettersson2019}, which displaces the image, adds the receiver part
of $L_\mathrm{p}$: at most about 0.10 and \SI{0.01}{dB} for the small and 0.21
and \SI{0.19}{dB} for the large class, at the \ang{10} mask and the strongest winds.
% source: L_rx_collection_dB (L_c) and L_rx_pointing_dB (receiver part of L_p) of src/link_budget/link/budget.py at 10 deg elevation, 10 m wind 0-19.6 m/s: small 0.097-0.103 / 0.006-0.007 dB, large 0.185-0.210 / 0.169-0.187 dB (largest
% UKMO 2024 wind on the grid 19.6 m/s, at the observatories 10.4 m/s).

\emph{Extinction.} At \SI{1550}{nm}, away from molecular absorption lines,
only aerosol absorption and scattering need to be considered~\cite{Giggenbach2023}. The extinction coefficient $\alpha$ of Kim
et~al.~\cite{Kim2001}, computed from the surface visibility, is applied
through a uniform layer of depth $H$ above the station,
$L_\mathrm{e} = -(10/\ln 10)\,\alpha H/\sin\varepsilon$ at elevation
$\varepsilon$, with $H = \SI{1}{km}$ in the base model. This is the effective
height of the aerosol extinction in the visible, which decreases at longer
wavelengths~\cite{Shchelkanov2004}, so \SI{1}{km} is an upper estimate at
\SI{1550}{nm}.
% source: Shchelkanov 2004 Sec. 1: H0 = tau/alpha(0), "the height of the homogeneous
% atmosphere"; abstract: mean effective height "decreases from 1 km in visible range to 0.2-0.3 km" at 8-12 um; Sec. 3:
% "decreases with wavelength from 1 to 0.2 km" over 0.44-12 um.
% source: src/link_budget/link/channel/atmosphere.py (kim_extinction_db_per_km); configs/model.yml (atmosphere.extinction.model kim, layer_depth_km 1.0; atmosphere.mie.model none)
The layer starts at the station, because its extinction is derived from the
visibility at the station; since it is referenced to the local ground, like the
turbulence profile, the altitude of a station enters the budget only through
the geometry and the local weather.
% source: src/link_budget/link/budget.py (extinction layer and turbulence moments in heights above ground)

\emph{Turbulence and scintillation.} The refractive-index structure parameter
follows the Hufnagel--Valley profile of ITU-R P.1621~\cite{ITU2015P1621},
\begin{multline}
  C_n^2(h) = 0.00594\,(v/27)^2\,(10^{-5}h)^{10}\,e^{-h/1000} \\
  + 2.7\times10^{-16}\,e^{-h/1500} + C_0\,e^{-h/100},
  \label{eq:hv}
\end{multline}
with $h$ in metres above ground up to \SI{20}{km},
$C_0 = \SI{1.7e-14}{m^{-2/3}}$ and the RMS wind $v$ given by the \SI{10}{m} wind
$v_{10}$ of the weather data as
$v^2 = v_{10}^2 + 33.11\,v_{10} + 360.31$~\cite{ITU2015P1621}. The same
generic profile applies at every station, and the
validation below shows it to be conservative at low elevation; through aperture averaging its
effect falls mainly on the \SI{0.28}{m} aperture.
% source: src/link_budget/link/budget.py (_precompute_turbulence_integrals, wind_rms_sq); configs/model.yml (cn2_reference_m_neg_two_thirds 1.7e-14, terminal_height_agl_m 0.0, integration_top_m_agl 20000.0)
The aperture-averaged log-irradiance variance follows ITU-R
P.1622~\cite{ITU2022P1622},
\begin{equation}
  \sigma_I^2 = \frac{\sigma_\mathrm{R}^2}{1 + 1.1\left(D^2\sin\varepsilon/(\lambda z_0)\right)^{7/6}},
  \label{eq:scintillation}
\end{equation}
where the point-receiver variance $\sigma_\mathrm{R}^2$, which grows as
$\sin^{-11/6}\varepsilon$, and the scintillation height $z_0$ are computed from
moments of~\eqref{eq:hv}, and $D$ is the outer diameter. Aperture averaging thus reduces the scintillation of
the \SI{1}{m} aperture far more than that of the \SI{0.28}{m} one. With all
quantities in SI units the coefficient is 1.1; ITU-R P.1622 prints \num{1.1e7}
for the wavelength in micrometres.
% source: src/link_budget/link/budget.py (evaluate, step 5); src/link_budget/link/channel/atmosphere.py (aperture_averaging_factor); rytov 1.386 at 10 deg with v10 = 0, computed from the turbulence integrals of budget.py

\emph{Receiver.} The receiver is an InGaAs avalanche photodiode (APD) represented by its measured
sensitivity at \SI{125}{Mbit/s} OOK for an uncoded bit-error ratio (BER) of
$10^{-3}$~\cite[Tab.~IV]{Giggenbach2023}. In daylight, the sky background seen
through the filter and the detector field of view raises this threshold, through
the $Q$-factor model of an APD at optimal gain~\cite{Giggenbach2022}, by at
most about \SI{0.17}{dB} for the small and \SI{0.47}{dB} for the large class,
reached at the \ang{10} mask.
% source: configs/model.yml, receiver (sensitivity_w 9.6e-9, test_data_rate_bps 125e6, target_uncoded_ber 1e-3;
% background.filter_bandwidth_nm 40.0); ApdBackgroundPenalty.penalty_db of src/link_budget/link/channel/background.py
% with the sky radiance of budget.py, at 10 deg: 0.165 / 0.471 dB.

\emph{Outage and volume.} The link transmits at the fixed rate
$R_\mathrm{b} = \SI{125}{Mbit/s}$ whenever the instantaneous detector power
exceeds the threshold $P_\mathrm{th}$. With unit-mean lognormal scintillation
and the fade model of~\cite{Giggenbach2008}, the fraction of time below
threshold is
\begin{equation}
  p_\mathrm{out} = \Phi\!\left(\frac{\ln(P_\mathrm{th}/P_\mathrm{R}) + \sigma_I^2/2}{\sigma_I}\right),
  \label{eq:outage}
\end{equation}
with powers in linear units and $\Phi$ the standard normal distribution
function. A sample of duration $\Delta t_n$ contributes
\begin{equation}
  V_n = R_\mathrm{b}\,(1-p_{\mathrm{out},n})\,(1-c_n/100)\,a_n\,s_n\,\Delta t_n,
  \label{eq:sample-volume}
\end{equation}
where $c_n$ is the cloud cover in percent (\cref{sec:model-weather}),
$a_n\in[0,1]$ the part of the sample after acquisition and $s_n\in\{0,1\}$ the
Sun exclusion; the volume of a pass is the sum of $V_n$ over its samples.
% source: src/link_budget/link/channel/fading.py (outage_probability); src/link_budget/link/budget.py (evaluate: outage, Acquisition_fraction, Sun_excluded, clear_sky_fraction, Data_real_Mbit); src/link_budget/core/results.py (pass_volumes)
The outage criterion~\eqref{eq:outage} accounts for the lognormal fades
(\cref{sec:model-satellites}): a sample is credited half its time when its mean
power exceeds the threshold by $e^{\sigma_I^2/2}$. A hard threshold on the mean power, which
credits a sample fully whenever its mean margin is positive and not at all
otherwise, would move this step down to the threshold itself: for \SI{10}{m} winds up to
\SI{4}{m/s}, the 90th percentile at the observatories, by
\SIrange{1.3}{1.6}{dB} for the POGS at the mask and less than \SI{0.3}{dB}
above \ang{20}, and by at most \SI{0.15}{dB} for the observatories; stronger
winds would move it further.
% source: eq:hv and eq:scintillation integrated from 0 to 20 km for v10 = 0 and 4 m/s (as in the validation of sec:model-link): D = 0.279 m: sigma_I^2 = 0.584-0.754 at 10 deg, 0.099-0.131 at 20 deg, shift (10/ln10) sigma_I^2/2 = 1.27-1.64 dB and 0.22-0.28 dB; D = 1 m: sigma_I^2 = 0.050-0.067 at 10 deg, shift 0.11-0.15 dB
Fades are counted as lost line-rate time, without interleaving or coding gain,
so the volumes are gross line bits at the raw BER of $10^{-3}$, before forward
error correction or protocol overhead.
% source: configs/model.yml (link.data_rate_bps comment: FEC and protocol overhead are not deducted); README.md line 232

The rate is fixed because the sensitivity of the receiver is measured at that
rate~\cite[Tab.~IV]{Giggenbach2023}; a lower rate would lower the threshold but
also the volume of every closed second. At a fixed rate, the \SI{11.3}{dB} of
extra receive gain of the \SI{1}{m} aperture (\cref{tab:link-parameters},
computed before rounding) buys closed time, not throughput.
% source: G_R difference 11.34 dB (125.856 - 114.515) (tab:link-parameters, computed with src/link_budget/link/budget.py)

\emph{Validation.} The budget reproduces the published OSIRISv1 link budget
of~\cite[Tab.~V]{Giggenbach2023} within \SI{0.1}{dB} at \ang{30} elevation and
at zenith.
% source: tests/link/test_published_link_budget.py (within 0.1 dB at 30 deg and zenith)
For the scintillation, Moll et~al.~\cite{Moll2022} measured, from
OSIRISv1 on Flying Laptop to a \SI{0.4}{m} telescope at \SI{1550}{nm}, a median fading
margin for a \SI{1}{\percent} fade probability of
\SI{4.2}{dB} at \ang{10} and
\SI{1.9}{dB} at \ang{20}, with 10th to 90th percentiles of
\SIrange{2.4}{6.0}{dB} and \SIrange{1.0}{2.8}{dB}.
% source: Moll et al. 2022 (preprint), Sec. 5.2: "Fading loss at the lower bound (10 % quantile) is 2.4 dB, median value is
% 4.2 dB and upper bound (90 % quantile) is 6.0 dB. This results in a dynamic of 4.2+-1.8 dB. At 20 deg elevation we have
% 1.9+-0.9 dB."
% source: docs/references/state_of_the_art.md line 302 (Moll et al. 2022: 4.2 +- 1.8 dB at 10 deg, 1.9 +- 0.9 dB at 20 deg, p_thr = 0.01, 40 cm)
For the same aperture and surface winds of \SIrange{0}{4}{m/s}, the model gives
\SIrange{6.5}{7.6}{dB} and \SIrange{2.4}{2.8}{dB}, respectively: it is
conservative at low elevation.
% source: computed with the turbulence integrals of src/link_budget/link/budget.py (D = 0.4 m; 6.53 / 7.63 dB at 10 deg and 2.36 / 2.76 dB at 20 deg for v10 = 0 / 4 m/s); 4.0 m/s is the 90th percentile of the hourly UKMO 10 m wind at the six observatories in 2024 (data/weather/2024-01-01_2024-12-31/*.parquet)

\begin{table}[!t]
  \centering
  \caption{Main link parameters}
  \label{tab:link-parameters}
  \setlength{\tabcolsep}{4pt}
  \begin{tabular}{@{}lll@{}}
    \toprule
    Parameter & Observatory OGS & POGS \\
    \midrule
    \multicolumn{3}{@{}l}{\emph{Link and transmitter}} \\
    Wavelength & \multicolumn{2}{c}{\SI{1550}{nm}} \\
    Data rate, modulation & \multicolumn{2}{c}{\SI{125}{Mbit/s} OOK (gross)} \\
    Mean source power & \multicolumn{2}{c}{\SI{30}{dBm}, \SI{1}{dB} internal loss} \\
    Beam divergence (FWHM) & \multicolumn{2}{c}{\SI{1}{mrad}, $G_\mathrm{T} = \SI{70.4}{dB}$} \\
    TX pointing & \multicolumn{2}{c}{\SI{500}{\micro rad} bias, no jitter (\SI{3.01}{dB})} \\
    \midrule
    \multicolumn{3}{@{}l}{\emph{Ground receiver}} \\
    Aperture diameter & \SI{1}{m} & \SI{0.279}{m} \\
    Obscuration ratio & 0.25 & 0.34 \\
    Receive gain $G_\mathrm{R}$ & \SI{125.9}{dB} & \SI{114.5}{dB} \\
    Optics transmission $\eta_\mathrm{R}$ & 0.8 & 0.8 \\
    Effective focal length & \SI{2.31}{m} & \SI{1.12}{m} \\
    Detector diameter & \multicolumn{2}{c}{\SI{200}{\micro m}} \\
    RX tracking error & \multicolumn{2}{c}{\SI{4}{arcsec} RMS (\SI{19.4}{\micro rad})} \\
    Sensitivity (BER $10^{-3}$) & \multicolumn{2}{c}{\SI{9.6}{nW} (\SI{-50.2}{dBm})} \\
    Background filter & \multicolumn{2}{c}{\SI{40}{nm}} \\
    \bottomrule
  \end{tabular}
  % source: configs/model.yml (link, transmitter, receiver, ground_optics, atmosphere, mission_logic); configs/catalog.yml (gs_type of each site set)
  % source: G_T 70.45 dB, G_R 125.86 / 114.51 dB, TX pointing 3.0103 dB and sensitivity -50.18 dBm computed with src/link_budget/link/budget.py
\end{table}

\subsection{Weather and Clouds}
\label{sec:model-weather}

Clouds, visibility and wind come from NWP models
through the historical-forecast service of
Open-Meteo~\cite{Zippenfenig2024,OpenMeteo2026}. Every site takes its weather
from one global model, so that no model border crosses the study area and the
clouds of all sites, taken from the same field at every hour, keep their
spatial correlation. The base
study uses the UK Met Office global deterministic model
(UKMO)~\cite{MetOffice2026}, the one of the two with the higher nominal
resolution (about \SI{10}{km} against \SI{13}{km}~\cite{OpenMeteo2026}); the Global Forecast System (GFS) of the US
National Oceanic and Atmospheric Administration~\cite{NOAA2026} is the
alternative model, with which every robustness variant is repeated
(\cref{sec:model-variants}).
% source: Open-Meteo historical-forecast API page (OpenMeteo2026), Data Sources table: "UKMO Global... 0.09 deg (~10 km)",
% "GFS... 0.11 deg (~13 km)" (rechecked 2026-11-23); the API returns cloud_cover of gfs_global on a 0.117 deg longitude grid
% and of UKMO on 0.094 x 0.141 deg, nearly the same cell area at 40 N, hence "nominal" resolution, not "finer grid".
% source: configs/model.yml (settings.weather_model and its comment); configs/studies/iberia_2024_ukmo.yml (ukmo_global_deterministic_10km), iberia_2024_gfs.yml (gfs_global)
The hourly series of total cloud cover, visibility and \SI{10}{m} wind at each
station are interpolated linearly in time onto the \SI{1}{s} samples; visibility
feeds the extinction and wind the turbulence profile.
% source: src/link_budget/sources/weather.py (hourly cloud_cover, visibility, wind_speed_10m); src/link_budget/workflow/synchronize.py (np.interp)

Clouds are taken as opaque~\cite{ITU2015P1621}: the received power and the
outage~\eqref{eq:outage} are conditional on a clear line of sight. In the base
model the cloud cover is read as the probability that the line of sight is
blocked, so it weights the line rate in~\eqref{eq:sample-volume} and the pass
volume is an expected volume; this reading, also used by Capelle
et~al.~\cite{Capelle2019}, needs no threshold. A cell-averaged cover is not, however, the
blockage probability of one line of sight, and the binary treatment
of \cref{sec:model-variants} tests the reading by taking the
link as either open or blocked: the factor $(1-c_n/100)$
of~\eqref{eq:sample-volume} becomes one for a cover below a threshold
$c_\mathrm{th}$ and zero otherwise. Re-acquisition after a blockage is not
modelled.
% source: Capelle et al. 2019 (docs/references), Sec. 4.2.1: data rate "proportional to the cloud cover", d_v = mu (1 - c_v),
% with ERA-Interim cloud cover 1990-2010.
% source: src/link_budget/link/budget.py (clear_sky_fraction = 1 - cloud_cover/100, or cloud_cover < cloud_clear_below_percent); configs/model.yml (atmosphere.clouds.model cloud_cover_fraction; alternative cloud_cover_threshold)

\begin{figure}[!t]
  \centering
  \includegraphics[width=\columnwidth]{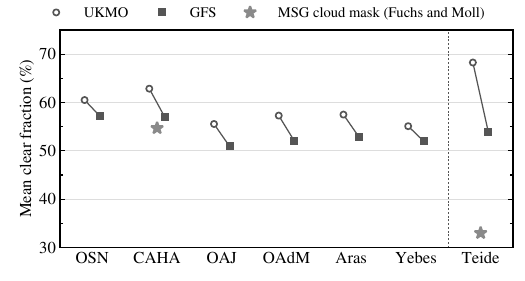}
  \caption{Mean clear fraction $1-\bar{c}/100$ of each observatory over
    the hours of 2023 and 2024 with each weather model (the two joined by a
    line), and single-site availability from five years (2008--2012) of MSG
    cloud masks~\cite{Fuchs2015} at Calar Alto and at Iza\~{n}a, the site of the
    Teide Observatory, which those authors judged biased by clouds below the
    station. The dotted line separates the Teide Observatory from the six
    peninsular observatories.}
  \label{fig:domain}
\end{figure}
% source (fig:domain): docs/paper/scripts/fig_domain.py (weather files of data/weather/<year>; Fuchs & Moll 2015 Table VI).

These clouds have known limits: a model cell of about \SI{10}{km} does not
resolve an optical line of sight~\cite{CCSDS2024}, hourly fields are coarser
than the \SI{15}{min} satellite cloud masks of earlier diversity
studies~\cite{Fuchs2015}, and the cover is that
of the whole column, so at a summit station it also counts clouds that lie
below the station and do not block its line of sight.

Satellite cloud masks share this weakness
(\cref{sec:related-diversity}); at Calar Alto the NWP fields give
\SIrange{57}{63}{\percent} of clear sky, against an availability of
\SI{54.7}{\percent} from five years of MSG cloud masks with a different
definition and period (\cref{fig:domain}), so at this summit the NWP clear
fraction is not below the satellite record. Nor do the layered covers of the
same models separate these clouds: the low, mid and high covers are fixed bands
up to \SI{3}{km}, from 3 to \SI{8}{km} and above~\cite{OpenMeteo2026}, so a
summit at 1 to \SI{3}{km} lies within the low band. The covers on pressure
levels are estimated from relative humidity for UKMO and archived only from
August 2024; GFS provides them natively, but over the common hours of 2024 the
two models place about \SI{10}{\percent} (GFS) and \SI{60}{\percent} (UKMO) of
the cloud on these levels below Calar Alto, so the part of the cover to discount would depend
on the weather model. We therefore use the total cover at every station and
with both models, which at a summit errs towards fewer clear hours.
% source: open-meteo.com/en/docs (OpenMeteo2026 note), hourly variables: cloud_cover_low "Low level clouds and fog up
% to 3 km altitude", cloud_cover_mid "3 to 8 km", cloud_cover_high "from 8 km"; pressure levels: "Cloud cover is approximated
% based on relative humidity using Sundqvist et al. (1989)"; UKMO pressure-level fields in the historical-forecast archive from 2024-08-12
% (3402 of 8784 hours of 2024).
% source (GFS levels): open-meteo.com/en/docs/gfs-api, variable notes: "HRRR has no native pressure-level cloud cover; it is
% estimated from pressure-level relative humidity. GFS provides it natively." Share of the pressure-level column cover
% (16 levels 1000-100 hPa, maximum / random overlap) lying below the station, on the 3402 hours with UKMO levels:
% Calar Alto GFS 8 / 10 %, UKMO 60 / 63 %; Sierra Nevada 2-3 / 22-32 %; Sevilla 0 / 0 %.
% source: Fuchs & Moll 2015, postprint elib.dlr.de/92544, Table VI (p_i: Calar Alto 54.7, Izana* 33.0 at 28.30 N,
% 16.50 W) and Appendix A ("MSG2 cloud mask data do not suitably reflect the mountain top location of these sites, with
% clouds lingering below the actual station location. Thus, Izana and La Palma unfortunately had to be excluded");
% Sec. III: MSG SEVIRI cloud mask MSGCLMK, 3 km at nadir, 15 min, 2008-2012, p_i = fraction of samples without cloud.
% NWP: data/weather/<year>/{ot,caha}_<digest>.parquet, 1 - mean(cloud_cover)/100 (see sec:model-stations comment).
% source: docs/references/state_of_the_art.md line 5 (CCSDS 140.1-G-2 resolution; summit bias) and line 49 (MSG cloud mask at 3 km and 15 min in Fuchs & Moll 2015)

\subsection{Robustness and Margin Studies}
\label{sec:model-variants}

The base study uses UKMO weather in 2024 and the model above. Each of the
following variants changes one element of it and selects its own networks.
The cloud, haze and year variants are run with both weather models and, with
the two 2024 studies (UKMO and GFS), form the twelve robustness studies; the two
margin studies, run with UKMO only, bring the total to fourteen:
\begin{itemize}
  \item \emph{Weather model}: GFS instead of UKMO.
  \item \emph{Binary clouds}: thresholds $c_\mathrm{th}$ of 20, 50 and
  \SI{80}{\percent}. A low threshold blocks the link under scattered cloud and
  a high one only under a nearly overcast sky, so the three bracket the
  probabilistic reading.
  \item \emph{Haze layer}: the extinction layer ends \SI{1}{km} above sea
  level, so that a station at altitude $h_\mathrm{s}$ crosses the depth
  $H=\max(0,\,\SI{1}{km}-h_\mathrm{s})$. It represents a haze confined to the
  lowlands: five of the six observatories and 175 of the 1068 cells clear
  it.
  \item \emph{Year}: 2023, with the element sets and weather of that year. The
  networks selected for 2024 are also scheduled with the 2023 passes and
  compared with the networks reselected for 2023.
  \item \emph{Link margin}: transmit power of 33 and \SI{36}{dBm}, which adds
  \num{3} and \SI{6}{dB} to every sample of both classes. The margin acts on
  the link, not on the clouds, so these studies use only UKMO in 2024. The
  first step equals the static pointing bias, which a transmitter without bias
  would recover; the second adds about the \SIrange{2.3}{3.4}{dB} by which the
  modelled fading margin at \ang{10} exceeds the measurement
  of~\cite{Moll2022}.
\end{itemize}
Turbulence keeps the generic profile~\eqref{eq:hv} in every study.
% source: configs/studies/iberia_2024_{ukmo,gfs}.yml (base); iberia_2024_{ukmo,gfs}_clouds{20,50,80}.yml (clouds: model cloud_cover_threshold, clear_below_percent 20/50/80); iberia_2024_{ukmo,gfs}_haze_top_1km.yml (extinction: layer_depth_km null, layer_top_km_asl 1.0); iberia_2023_{ukmo,gfs}.yml (period 2023-01-01 to 2023-12-31, no model overrides); iberia_2024_ukmo_margin{3,6}db.yml (transmitter tx_power_dbm 33.0 and 36.0, UKMO 2024 only)
% source: src/link_budget/link/budget.py (extinction depth = max(0, extinction_top_km_asl - hgs_km)); configs/catalog.yml (observatory altitudes 2896, 2168, 1957, 1570, 1280 and 980 m); data/grids/iberia_25km_9496ce0c5d55.json (175 of 1068 sites with alt >= 1000 m)
% source: 2.3-3.4 dB = (6.5 to 7.6 dB modelled) - 4.2 dB measured at 10 deg, from the validation paragraph of sec:model-link

%% file: sections/selection.tex
\section{Network Volume and Station Selection}
\label{sec:selection}

Each satellite and each study is treated separately, so every orbit receives
its own network.

\subsection{Network Volume as Weighted Interval Scheduling}
\label{sec:selection-volume}

Let $\mathcal{C}$ be the set of candidate sites, with
$N=|\mathcal{C}|=\num{1068}$ for the POGS grid, and $\mathcal{P}_s$ the passes of
the satellite over site $s$ during the year.
% source: results/iberia_2024_ukmo/tables/iberia_25km/annual_iss.csv (1068 station rows)
A pass $p$ occupies the half-open interval $[a_p,b_p)$ from its first sample to
the end of its last one and carries the volume $w_p\ge 0$, the sum
of~\eqref{eq:sample-volume} over its samples. Clouds enter only through $w_p$;
the pass keeps its whole interval.
% source: src/link_budget/core/results.py (pass_volumes)
The satellite has one terminal, so it serves at most one station at a time, and
a pass is used completely or not at all, without handover during a pass, since every acquisition costs \SI{20}{s} (\cref{sec:model-satellites}). For a
network $S\subseteq\mathcal{C}$ with passes
$\mathcal{P}(S)=\bigcup_{s\in S}\mathcal{P}_s$, a feasible schedule is a set
$\mathcal{A}\subseteq\mathcal{P}(S)$ of pairwise disjoint intervals, and the
network volume is
\begin{equation}
  V(S)=\max_{\mathcal{A}\subseteq\mathcal{P}(S)\ \text{feasible}}\ \sum_{p\in\mathcal{A}} w_p,
  \qquad V(\emptyset)=0.
  \label{eq:network-volume}
\end{equation}
This is weighted interval scheduling on one machine, solvable exactly in
polynomial time~\cite{Kolen2007}, here by dynamic programming. With the $n$ passes of $\mathcal{P}(S)$ indexed
so that $b_1\le\dots\le b_n$ and $\pi(i)=\max\{j: b_j\le a_i\}$ the last pass that
ends before pass $i$ starts ($\pi(i)=0$ if none), the optimal volume $B_i$ over
the first $i$ passes obeys
\begin{equation}
  B_0=0,\qquad B_i=\max\bigl(B_{i-1},\; w_i+B_{\pi(i)}\bigr),
  \label{eq:wis-recurrence}
\end{equation}
and $V(S)=B_n$. Sorting and binary search cost $O(n\log n)$, so any candidate
network is evaluated exactly and fast, which the selection below exploits.
% source: src/link_budget/network/scheduling.py (weighted_interval_scheduling)

\emph{Meaning of $V(S)$.} The schedule is computed with the cloud cover of every
station known for the whole year in advance. With the cover read as a
probability (\cref{sec:model-weather}), the pass volumes are expected volumes
and the schedule maximises the expected network volume under that NWP field.
$V(S)$ is therefore the upper bound for a scheduler that uses the same NWP
field, or less information, such as earlier forecasts~\cite{Polnik2021}; it is
not a bound for a scheduler that would know which samples are clear (\cref{sec:results-robustness}).

\subsection{Selection Problem}
\label{sec:selection-complexity}

The selection problem for a network of $k$ stations is
\begin{equation}
  V^\star_k=\max_{S\subseteq\mathcal{C},\ |S|=k} V(S).
  \label{eq:selection-problem}
\end{equation}
$V$ is monotone: a schedule of $S$ remains feasible for any $T\supseteq S$, so
$V(S)\le V(T)$. Problem~\eqref{eq:selection-problem} contains maximum coverage,
so it is NP-hard and cannot be approximated in polynomial time within a factor
better than $1-1/e$ unless $\mathrm{P}=\mathrm{NP}$
(Appendix~\ref{app:np-hardness}).

\emph{Loss of submodularity.} When the passes of different sites either coincide
or are disjoint, as in the reduction of Appendix~\ref{app:np-hardness}, $V$ is a
coverage function, and greedy selection achieves at least $(1-1/e)V^\star_k$,
the guarantee for monotone submodular functions~\cite{Nemhauser1978}. Partially
overlapping passes break this property. Consider three sites: $X$ has a long
pass on $[0,2)$ with volume $10$, and $Y$ and $Z$ have short passes on $[0,1)$ and
$[1,2)$ with volume $6$ each. Then
\begin{equation}
  \begin{gathered}
    V(\{X\})=V(\{X,Y\})=V(\{X,Z\})=10,\\
    V(\{Y,Z\})=V(\{X,Y,Z\})=12.
  \end{gathered}
  \label{eq:counterexample}
\end{equation}
The marginal volume of $Z$ is $0$ when added to $\{X\}$ but $2$ when added to
the larger set $\{X,Y\}$, which violates diminishing returns. Greedy selection
fails accordingly: for $k=2$ it first takes $X$, the best single site, and ends
with $10$, whereas the optimal pair $\{Y,Z\}$ yields $12$ without $X$. The quality of the selection must therefore be measured
(\cref{sec:selection-validation}), and exhaustive search is out of reach beyond
pairs: there are $\binom{N}{2}=\num{569778}$ pairs but
$\binom{N}{10}\approx\num{5.1e23}$ networks of ten stations.
% source: computed from N = 1068 (math.comb(1068, 2) = 569778, math.comb(1068, 10) = 5.10e23)

\subsection{Greedy Selection with Swap Search}
\label{sec:selection-greedy}

The selection maximises the volume of~\eqref{eq:network-volume} in two stages,
up to $K=10$ stations, beyond which a further station adds little (\cref{sec:results-networks}).
% source: configs/studies/iberia_2024_ukmo.yml (selection: size 10, swaps_up_to 10)
\begin{enumerate}
  \item \emph{Greedy construction.} Starting from $G_0=\emptyset$, for
  $k=1,\dots,K$ the free candidate with the largest marginal volume
  $V(G_{k-1}\cup\{s\})-V(G_{k-1})$ is added, giving nested networks
  $G_1\subset\dots\subset G_K$, where $G_1$ is the best single site.
  \item \emph{Swap search.} For each size $k$ separately, starting from $G_k$,
  every round evaluates all one-for-one exchanges of a selected station for a
  free candidate and applies the best one if it increases the volume; the
  search stops when no exchange does.
\end{enumerate}
% source: src/link_budget/network/selection.py (greedy_selection, swap_search, select_network)
The search terminates because $V$ increases strictly with every accepted
exchange. Its result $\tilde{S}_k$ is a local optimum with respect to single
swaps, with $V(\tilde{S}_k)\ge V(G_k)$, but not necessarily the global optimum,
and the networks of consecutive sizes need not be nested.
In~\eqref{eq:counterexample}, one exchange of $X$ for $Z$ turns the greedy pair
$\{X,Y\}$ into the optimal pair $\{Y,Z\}$.

\subsection{Measuring the Quality of the Selection}
\label{sec:selection-validation}

Two checks measure how far the selected networks may lie from the optimum
of~\eqref{eq:selection-problem}, for each orbit and each study.

\emph{Exhaustive search for one and two stations.} All $N$ single sites and all
\num{569778} pairs are evaluated, which gives $V^\star_1$ and $V^\star_2$
exactly. For the greedy network $S=G_k$ and the swap network $S=\tilde{S}_k$ we
compute the relative shortfall
$\delta_k=\bigl(V^\star_k-V(S)\bigr)/V^\star_k$. The case $k=2$ is the smallest
at which greedy can fail, as~\eqref{eq:counterexample} shows, and the largest
that exhaustive search reaches.
% source: configs/studies/iberia_2024_ukmo.yml (exact_up_to: 2); src/link_budget/network/selection.py (best_subset)

\emph{Whole-grid bound.} For larger networks the optimum is unknown, but
monotonicity gives $V^\star_k\le V(\mathcal{C})$ for every $k$, where
$V(\mathcal{C})$ is the volume of a network with a POGS in every one of the $N$
cells, obtained by one solution of~\eqref{eq:wis-recurrence} over all passes.
For a selected network $S$ of $k$ stations it bounds the shortfall as
\begin{equation}
  \delta_k\le 1-\frac{V(S)}{V(\mathcal{C})}.
  \label{eq:grid-bound}
\end{equation}
The bound is loose for small $k$, since it allows $N$ stations, but becomes
informative as the network curve saturates. $V(\mathcal{C})$ also answers a
question of its own: if it falls below the volume of an observatory, no number
of POGS on the grid matches that observatory.

%% file: sections/results.tex
\section{Results}
\label{sec:results}

All volumes are annual gross volumes over 2024 in Tbit/yr, for the base study
(UKMO clouds read as a probability, reference terminal of
\cref{tab:link-parameters}) unless stated otherwise. A network volume is that of
the optimal schedule of \cref{sec:selection-volume}, and every network is selected by greedy selection with
swaps (\cref{sec:selection-greedy}).
% Units: the CSVs store Mbit; 1 Tbit = 1e6 Mbit (MBIT_PER_TBIT, src/link_budget/core/results.py).
% source: configs/studies/iberia_2024_ukmo.yml (base study); results/iberia_2024_ukmo/tables/

\subsection{Single Stations}
\label{sec:results-single}

\begin{figure*}[!t]
  \centering
  \includegraphics[width=\textwidth]{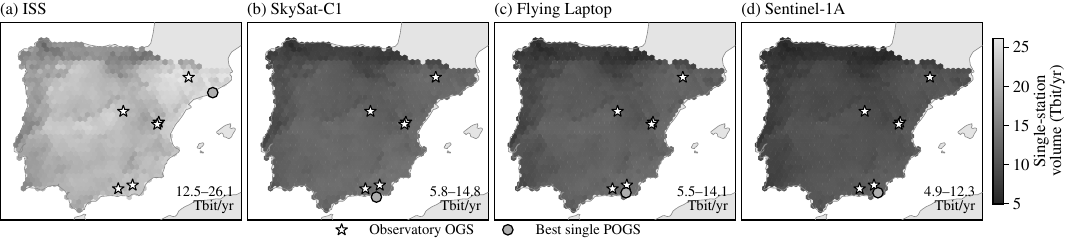}
  \caption{Annual volume of a single POGS in each cell of the \SI{25}{km} grid
  for each satellite (UKMO, 2024), on a common colour scale, with the six
  observatory OGS (stars) and the best single POGS (filled circle). Each panel
  gives the range of the cell volumes.}
  \label{fig:single-maps}
\end{figure*}

\Cref{fig:single-maps} maps the volume of a single POGS in each of the 1068
cells, and the row ``Best POGS'' of \cref{tab:stations-needed} gives the best cell
of each orbit. The median cell collects \SIrange{17}{20}{\percent} less than the
best one for every orbit, and the three sun-synchronous orbits deliver about half
the volume of the ISS. The ten best cells lie in the north-east for the ISS
(\ang{41.4} to \ang{42.1}\,N, \ang{0.2}\,W to \ang{2.8}\,E) and in the south-east
for the sun-synchronous orbits (\ang{36.7} to \ang{38.1}\,N, \ang{0.9} to
\ang{3.2}\,W).
% source: results/iberia_2024_ukmo/tables/iberia_25km/annual_<sat>.csv, column real (Mbit / 1e6):
% max ISS 26.14, SkySat-C1 14.78, Flying Laptop 14.13, Sentinel-1A 12.27; median 21.33, 12.20, 11.40, 9.81
% (1 - median/max: 18.4, 17.5, 19.3, 20.0 %); ten largest values, coordinates decoded from the cell names
% gDDddnDDDdd[ew]: ISS 41.36-42.14 N, 0.21 W-2.82 E; SSO 36.69-38.05 N, 0.86-3.16 W.

The observatories collect \numrange{1.34}{1.67} times the volume of the best
cell for the ISS, \numrange{1.58}{1.80} times for SkySat-C1,
\numrange{2.30}{2.57} for Flying Laptop and \numrange{3.26}{3.70} for
Sentinel-1A. Unlike the POGS, they collect about as much from Sentinel-1A as from the
ISS, or more. The spread among the six observatories, \SIrange{12}{24}{\percent} between
the best and the worst, is small compared with this factor. Montsec is the best
observatory for the ISS and Calar Alto for the three sun-synchronous orbits, in
the regions of the best cells.
% source: ratio observatory real / maximum grid real, from results/iberia_2024_ukmo/tables/observatories/annual_<sat>.csv
% and results/iberia_2024_ukmo/tables/iberia_25km/annual_<sat>.csv; spread max/min - 1 over the observatories:
% ISS 24.4 %, SkySat-C1 13.5 %, Flying Laptop 11.9 %, Sentinel-1A 13.5 %; best observatory omt (ISS), caha (SSO).

\begin{figure*}[!t]
  \centering
  \includegraphics[width=\textwidth]{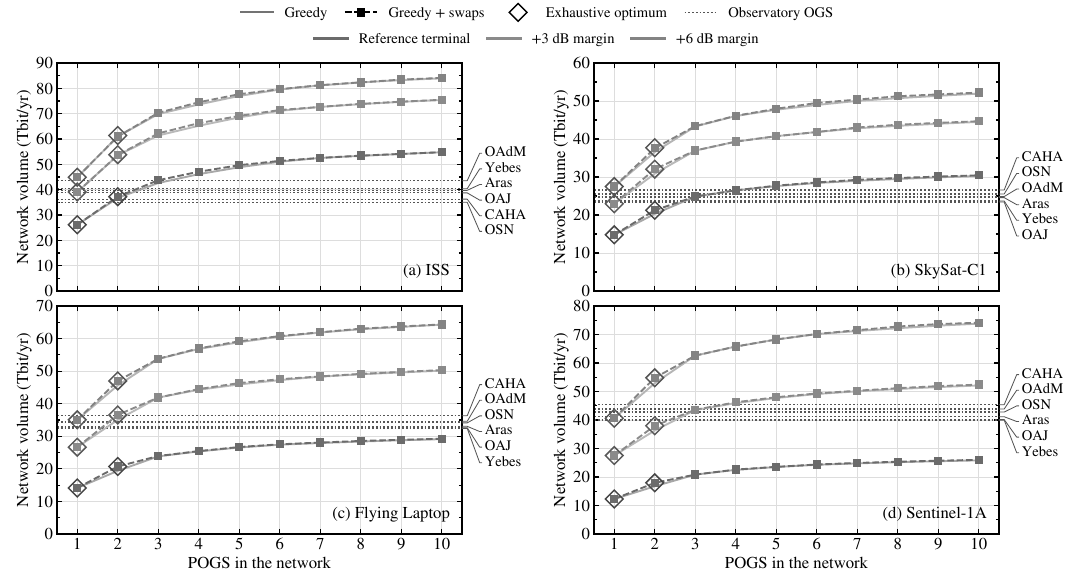}
  \caption{Network volume against the number of POGS (UKMO, 2024) for the
  reference terminal and with \SIlist{3;6}{dB} more transmit power, that is,
  more margin at every station (hues): greedy selection (light, solid), greedy selection with swaps
  (dashed) and exhaustive optimum for one and two stations (diamonds). Dotted:
  observatory OGS (\cref{sec:model-stations}), which the margin changes by at
  most \SI{0.15}{\percent}.}
  \label{fig:network-curves}
\end{figure*}

\begin{figure*}[!t]
  \centering
  \includegraphics[width=\textwidth]{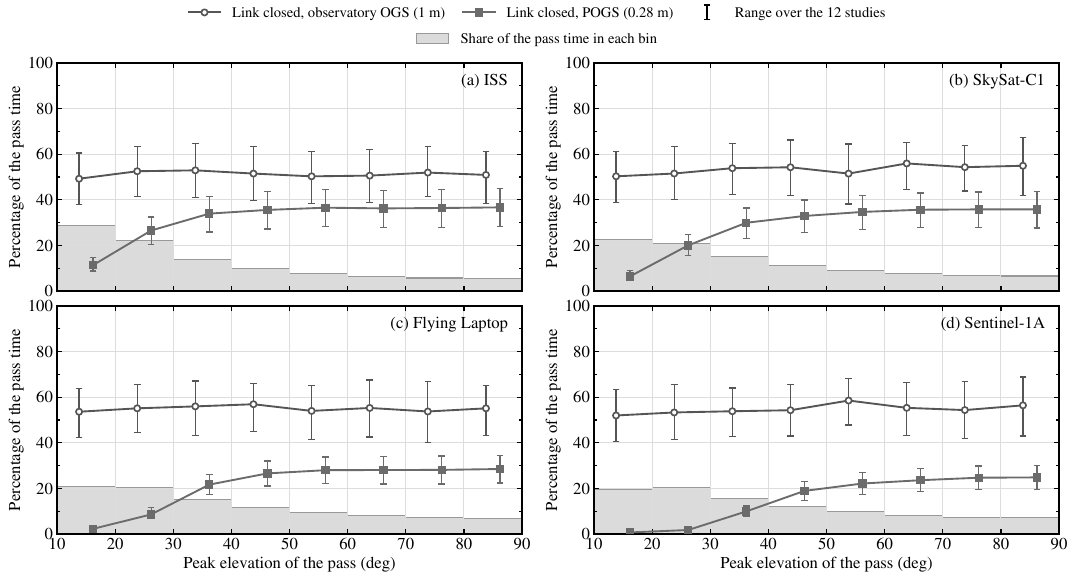}
  \caption{Fraction of the pass time with the link closed against the peak
  elevation of the pass, in \ang{10} bins, for the observatory OGS (\SI{1}{m})
  and the POGS of the grid (\SI{0.28}{m}), drawn slightly apart within each bin:
  base study (UKMO, 2024), with error bars spanning the twelve robustness
  studies of \cref{tab:studies}, base study included. Histogram: share of the pass time of a grid cell in
  each bin.}
  \label{fig:link-closure}
\end{figure*}

\subsection{Networks versus Observatories}
\label{sec:results-networks}

\begin{table}[!htb]
  \centering
  \caption{Annual volume $V$ (Tbit/yr) of each observatory OGS and number $k$ of
  POGS needed to match it, with the volumes of the best single POGS, of ten POGS
  and of a POGS in every cell (base study)}
  \label{tab:stations-needed}
  \footnotesize
  \setlength{\tabcolsep}{2.4pt}
  \begin{tabular}{@{}l*{4}{S[table-format=2.1]c}@{}}
    \toprule
    & \multicolumn{2}{c}{ISS} & \multicolumn{2}{c}{SkySat-C1}
    & \multicolumn{2}{c}{Flying Laptop} & \multicolumn{2}{c}{Sentinel-1A} \\
    \cmidrule(lr){2-3}\cmidrule(lr){4-5}\cmidrule(lr){6-7}\cmidrule(l){8-9}
    Station & {$V$} & $k$ & {$V$} & $k$ & {$V$} & $k$ & {$V$} & $k$ \\
    \midrule
    % source: V from results/iberia_2024_ukmo/tables/observatories/annual_<sat>.csv (real, Mbit / 1e6);
    % k from results/iberia_2024_ukmo/tables/iberia_25km/comparison_<sat>.csv (stations_to_match_swaps);
    Sierra Nevada     & 35.0 & 2 & 25.5 & 4$^{\dagger}$ & 34.1 & $>$10$^{\ast}$ & 42.8 & $>$10$^{\ast}$ \\
    Calar Alto        & 36.3 & 2 & 26.6 & 5$^{\dagger}$ & 36.3 & $>$10$^{\ast}$ & 45.4 & $>$10$^{\ast}$ \\
    Montsec           & 43.5 & 3 & 24.9 & 4$^{\dagger}$ & 34.6 & $>$10$^{\ast}$ & 43.8 & $>$10$^{\ast}$ \\
    Javalambre        & 38.7 & 3 & 23.4 & 3 & 32.6 & $>$10 & 40.1 & $>$10$^{\ast}$ \\
    Aras de los Olmos & 39.7 & 3 & 24.6 & 3 & 33.1 & $>$10$^{\ast}$ & 41.2 & $>$10$^{\ast}$ \\
    Yebes             & 40.4 & 3 & 23.7 & 3 & 32.4 & $>$10 & 40.0 & $>$10$^{\ast}$ \\
    \midrule
    % source: results/iberia_2024_ukmo/tables/iberia_25km/network_selection_swaps_<sat>.csv (swapped, n_stations = 1 and 10)
    Best POGS         & 26.1 & & 14.8 & & 14.1 & & 12.3 & \\
    Ten POGS          & 54.8 & & 30.4 & & 29.2 & & 26.0 & \\
    All 1068 cells    & 62.2 & & 34.0 & & 32.8 & & 29.2 & \\
    \bottomrule
  \end{tabular}\\[3pt]
  \parbox{\columnwidth}{\footnotesize $>$10: not matched by the ten selected POGS;
  $^{\ast}$nor by a POGS in every cell. $^{\dagger}$Fewer POGS not ruled out;
  every other count is the minimum.}
\end{table}

\Cref{fig:network-curves} shows the network volume against the number of POGS
and \cref{tab:stations-needed} the number of POGS needed to match each
observatory.
Except for three counts of SkySat-C1, these are the minima: the exhaustive
optimum of one POGS fewer falls short of the observatory
(\cref{sec:selection-validation}).
% source: fewest_proven of results/iberia_2024_ukmo/tables/iberia_25km/comparison_<sat>.csv (True for every ISS row and
% for the SkySat-C1 rows needing 3; empty for SkySat-C1 Calar Alto 5, Sierra Nevada 4, Montsec 4: the swap network of
% 3 reaches 24.84 Tbit against 24.86 for Montsec, and no exhaustive optimum exists beyond pairs).
The returns diminish quickly: the second POGS adds
\SIrange{42}{47}{\percent} of the single-station volume and the tenth only
\SIrange{2.2}{2.6}{\percent}, so that ten POGS collect about twice the volume of
the best single one for all four orbits (network gain $V(\tilde{S}_{10})/V(G_1)$,
\cref{tab:studies}). The curves for \SIlist{3;6}{dB} more margin in
\cref{fig:network-curves} are discussed in \cref{sec:results-margin}.
% source: results/iberia_2024_ukmo/tables/iberia_25km/network_selection_swaps_<sat>.csv, column swapped:
% (V2/V1 - 1) ISS 42.4, SkySat-C1 43.8, Flying Laptop 46.6, Sentinel-1A 46.3 %; (V10 - V9)/V1 2.61, 2.27, 2.16, 2.55 %.

Two or three POGS match each observatory for the ISS, and three to five for
SkySat-C1. For Flying Laptop and Sentinel-1A no network of up to ten POGS
matches any observatory: ten POGS reach \SIrange{80.5}{90.1}{\percent} of the
observatory volumes for Flying Laptop and \SIrange{57.4}{65.1}{\percent} for
Sentinel-1A. The whole-grid volume $V(\mathcal{C})$, the last row of
\cref{tab:stations-needed},
shows that more POGS would not change this for Sentinel-1A: a POGS in every
one of the 1068 cells collects only \SIrange{64}{73}{\percent} of the
observatory volumes. For Flying Laptop it exceeds only Javalambre and Yebes.
With this terminal, the number of POGS needed thus depends on the orbit far more
than on the observatory, and grows in the order of increasing orbital altitude
(\cref{tab:satellites}). The frontier, the lowest orbit for which ten
POGS no longer match every observatory (\cref{sec:introduction}), is that of
Flying Laptop, and Sentinel-1A lies beyond the reach of the whole grid.
% source: results/iberia_2024_ukmo/tables/iberia_25km/comparison_<sat>.csv (stations_to_match_swaps; NaN = not reached with 10)

\begin{table*}[t]
  \centering
  \caption{Number of POGS needed to match the observatory OGS in each study
  (range over the six observatories; $>$10: not matched by ten POGS), network
  gain $V(\tilde{S}_{10})/V(G_1)$ and bound~\eqref{eq:grid-bound} on the
  shortfall of the ten-station network (ranges over the four satellites)}
  \label{tab:studies}
  \footnotesize
  \setlength{\tabcolsep}{5pt}
  \begin{tabular}{@{}lcccccc@{}}
    \toprule
    & \multicolumn{4}{c}{POGS needed} & & \\
    \cmidrule(lr){2-5}
    Study & ISS & SkySat-C1 & Flying Laptop & Sentinel-1A
    & Network gain & Bound (\%) \\
    \midrule
    UKMO 2024 (base)                           & 2--3 & 3--5 & $>$10     & $>$10 & 2.06--2.12 & 10.3--11.8 \\
    UKMO 2024, binary clouds \SI{20}{\percent} & 2--3 & 2--3 & 5--$>$10  & $>$10 & 2.32--2.56 & 13.7--16.1 \\
    UKMO 2024, binary clouds \SI{50}{\percent} & 2--3 & 3--4 & $>$10     & $>$10 & 2.18--2.24 & 9.0--10.1 \\
    UKMO 2024, binary clouds \SI{80}{\percent} & 2--4 & 3--5 & $>$10     & $>$10 & 1.95--2.05 & 5.2--6.1 \\
    UKMO 2024, haze layer below 1 km           & 2--3 & 3--4 & $>$10     & $>$10 & 1.94--2.00 & 10.7--11.9 \\
    UKMO 2023                                  & 2--5 & 3--4 & $>$10     & $>$10 & 1.93--2.18 & 9.4--10.9 \\
    \midrule
    GFS 2024                                   & 2--3 & 3--4 & 9--$>$10  & $>$10 & 2.23--2.27 & 10.6--12.7 \\
    GFS 2024, binary clouds \SI{20}{\percent}  & 2--3 & 3    & 5--10     & $>$10 & 2.43--2.53 & 12.7--15.8 \\
    GFS 2024, binary clouds \SI{50}{\percent}  & 2--3 & 3--4 & 6--$>$10  & $>$10 & 2.31--2.37 & 10.2--11.5 \\
    GFS 2024, binary clouds \SI{80}{\percent}  & 2--3 & 3--4 & $>$10     & $>$10 & 2.14--2.26 & 7.3--8.4 \\
    GFS 2024, haze layer below 1 km            & 2--3 & 3    & 6--$>$10  & $>$10 & 2.09--2.18 & 11.6--12.8 \\
    GFS 2023                                   & 2--4 & 3    & $>$10     & $>$10 & 2.08--2.32 & 9.5--11.5 \\
    \midrule
    UKMO 2024, \SI{3}{dB} more margin          & 1--2 & 2    & 2         & 3--4  & 1.89--1.95 & 9.8--10.3 \\
    UKMO 2024, \SI{6}{dB} more margin          & 1    & 1    & 1--2      & 1--2  & 1.82--1.90 & 9.3--9.6 \\
    \bottomrule
  \end{tabular}
\end{table*}

\subsection{Why the Orbit Matters}
\label{sec:results-orbit}

\Cref{fig:link-closure} traces the advantage of the observatories to the
closed fraction of the pass time, the delivered volume divided by the volume
that the full rate would give over the whole pass. Over the year the
observatories close the link during \SIrange{51}{55}{\percent} of the pass time
for every orbit, the rest being lost mainly to clouds, whereas the POGS close it
during \SIlist{27;25;18;12}{\percent} from the ISS to Sentinel-1A.
% source: src/link_budget/reporting/elevation.py (closed_fraction = volume / (rate x duration)), duration-weighted over the
% bins of results/iberia_2024_ukmo/tables/{observatories,iberia_25km}/elevation_<sat>.csv (ISS, SkySat-C1, Flying Laptop,
% Sentinel-1A): observatories 0.511, 0.527, 0.550, 0.542; grid 0.266, 0.246, 0.175, 0.120.

The closed fraction of the observatories hardly depends on the peak elevation of
the pass, whereas that of the POGS grows with it. Passes that peak below \ang{20} close during
\SIlist{11;6;2;0.7}{\percent} of their duration for the POGS, against
\SIrange{49}{54}{\percent} for the observatories, and even passes above
\ang{80} close during only \SIrange{25}{37}{\percent} for the POGS. As a
result, passes that peak below \ang{30} carry \SIrange{39}{51}{\percent} of the
volume of the observatories but only \SIlist{34;23;13;4}{\percent} of that of the
POGS. The same pattern holds in every robustness
study, whose range the error bars show.
% source: results/iberia_2024_ukmo/tables/{observatories,iberia_25km}/elevation_<sat>.csv
% (ISS, SkySat-C1, Flying Laptop, Sentinel-1A); bin 10-20 deg closed_fraction_real:
% grid 0.113, 0.064, 0.022, 0.007; observatories 0.492, 0.503, 0.536, 0.520; bin 80-90 deg grid
% 0.367, 0.358, 0.285, 0.248; volume_share_pct_real of bins 10-20 + 20-30: observatories
% 51.1, 41.9, 41.2, 39.0 %; grid 34.5, 23.0, 12.7, 4.1 %. Bands: elevation_<sat>.csv of the twelve robustness studies.

\begin{figure*}[!t]
  \centering
  \includegraphics[width=\textwidth]{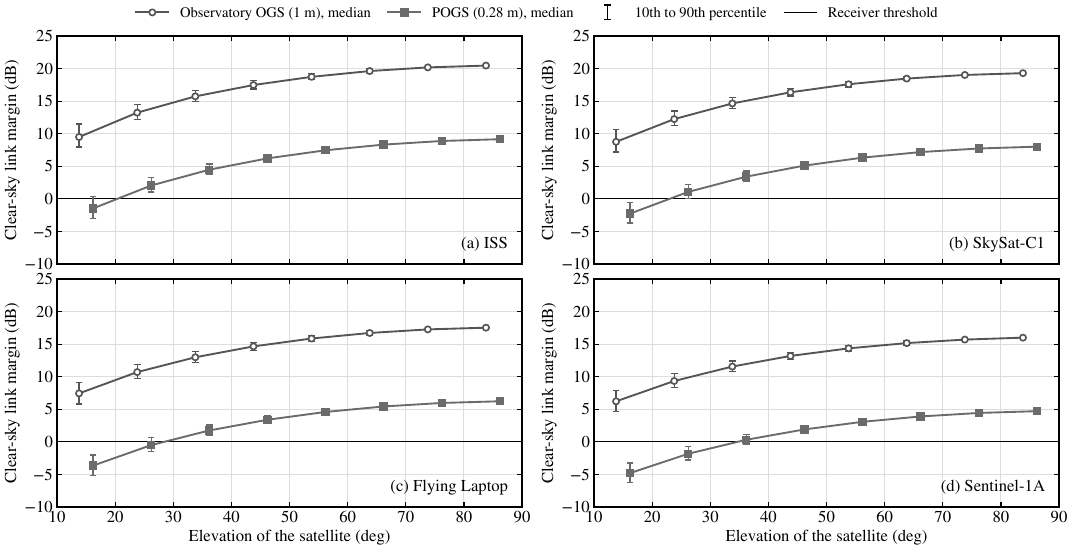}
  \caption{Clear-sky link margin against the instantaneous elevation of the
  satellite, in \ang{10} bins, for the observatory OGS (\SI{1}{m}) and the POGS of
  the grid (\SI{0.28}{m}), drawn slightly apart within each bin (UKMO, 2024): median
  over the stations of each class of the median (markers) and of the 10th and
  90th percentiles (bars) of their samples. Black line: receiver threshold.}
  \label{fig:link-margin}
\end{figure*}

The clear-sky link margin, binned by the instantaneous elevation of the
satellite rather than the peak elevation of the pass, explains these fractions
(\cref{fig:link-margin}). Over the year, the median
margin over the observatories falls from \SI{9.5}{dB} for the ISS to
\SI{6.2}{dB} for Sentinel-1A at
elevations of \SIrange{10}{20}{\degree} and from \SI{20.5}{dB} to \SI{16.0}{dB} above
\ang{80}. The median margin over the cells is
about \SI{11}{dB} lower:
from \SI{-1.5}{dB} for the ISS to \SI{-4.8}{dB} for Sentinel-1A at
\SIrange{10}{20}{\degree}, and from \SI{9.2}{dB} to \SI{4.7}{dB} above \ang{80};
it becomes positive above \ang{20} for the ISS and SkySat-C1 and above \ang{30}
for Flying Laptop and Sentinel-1A. The best cell of each orbit lies
within \SI{0.3}{dB} of these medians, and the 10th percentile of every
observatory stays at least \SI{3.9}{dB} above the threshold at every elevation.
% source (fig:link-margin): docs/paper/scripts/fig_link_margin.py on results/spain_portugal_2024_ukmo/tables/
% {observatories,spain_portugal_25km}/margin_<sat>.csv, restricted to the 1068 cells inside the peninsula polygon and to
% the six peninsular observatories (the per-cell results equal those of iberia_2024_ukmo; the iberia run kept the margin
% table for a few stations only). Smallest 10th percentile of the six observatories: 3.86 dB (Sentinel-1A, 10-20 deg).

% source (typical station, as fig:link-margin): docs/paper/scripts/fig_link_margin.py typical(), median over the stations of
% each class of margin_median_db per bin: observatories 10-20 deg 9.49, 8.76, 7.44, 6.22 dB; 80-90 deg 20.46, 19.30, 17.53,
% 16.00 dB; POGS 10-20 deg -1.47, -2.26, -3.65, -4.80 dB; 80-90 deg 9.16, 8.01, 6.23, 4.71 dB; first positive bin 20-30 deg
% (ISS 2.05, SkySat-C1 1.06 dB), 30-40 deg (Flying Laptop 1.75, Sentinel-1A 0.32 dB). Best cell minus typical POGS: at most
% 0.29 dB (ISS, 10-20 deg).
% source (best cell): results/iberia_2024_ukmo/tables/{observatories,iberia_25km}/margin_<sat>.csv (link_budget margin; median of
% Margin_total_dB per 10 deg bin of instantaneous elevation, base study). Observatories, six sites: 10-20 deg
% 6.17 (Sentinel-1A) to 9.85 dB (ISS); 80-90 deg 15.97 to 20.49 dB. POGS, best cell of each orbit (the four best
% cells agree within 0.2 dB): 10-20 deg -1.18, -2.17, -3.47, -4.75 dB; 80-90 deg 9.18, 8.03, 6.28, 4.73 dB; first bin
% with positive median 20-30 deg (ISS 2.14, SkySat-C1 1.13 dB), 30-40 deg (Flying Laptop 1.84, Sentinel-1A 0.32 dB).

\begin{figure*}[!t]
  \centering
  \includegraphics[width=\textwidth]{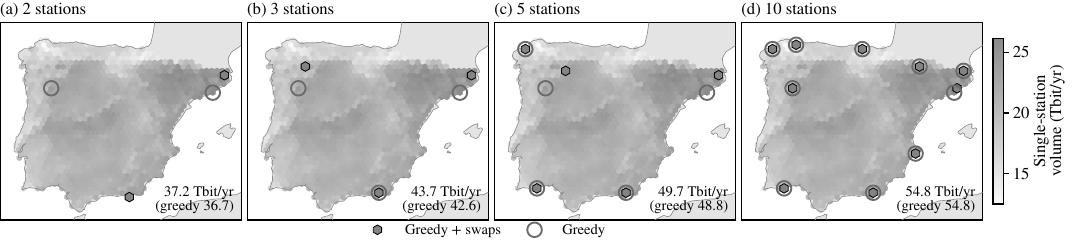}
  \caption{ISS networks of (a)~2, (b)~3, (c)~5 and (d)~10 POGS (UKMO, 2024),
  selected by greedy selection with swaps (filled hexagons) and by greedy selection alone (circles), over the
  volume of a single POGS in each cell. Each panel gives the volume of the swap
  network and, in parentheses, of the greedy network.}
  \label{fig:selected-networks}
\end{figure*}

\subsection{Link Margin}
\label{sec:results-margin}

In the two margin studies (\cref{sec:model-variants}), the observatory volumes change by at most \SI{0.15}{\percent} and
their closed fraction stays at \SIrange{51}{55}{\percent}. The closed fraction of
the POGS rises from the base values of \cref{sec:results-orbit} to
\SIlist{39;38;33;27}{\percent} with \SI{3}{dB} and \SIlist{45;46;44;40}{\percent}
with \SI{6}{dB}, from the ISS to Sentinel-1A, and the higher orbits gain the
most.

% source: configs/studies/iberia_2024_ukmo_margin{3,6}db.yml (model_overrides transmitter tx_power_dbm 33.0 / 36.0;
% configs/model.yml tx_power_dbm 30.0).

The margin acts on the low passes. For Sentinel-1A, the POGS passes that peak
below \ang{20} close during \SIlist{8;28}{\percent} of their duration with
\SIlist{3;6}{dB}, and the passes below \ang{30} carry \SIlist{23;34}{\percent} of
the POGS volume. The best single POGS collects \SIlist{27.5;40.6}{Tbit/yr} from
Sentinel-1A with \SIlist{3;6}{dB}, respectively, so the ratio of the observatory volumes to it falls to
\numrange{1.45}{1.65} with \SI{3}{dB} and \numrange{0.98}{1.12} with \SI{6}{dB}.
% source: results/iberia_2024_ukmo_margin{3,6}db/tables/iberia_25km/elevation_sentinel_1a.csv (bin 10-20 closed_fraction_real
% 0.084, 0.277; volume_share_pct_real bins 10-20 + 20-30: 22.7, 33.6 %).

The frontier moves accordingly (\cref{fig:network-curves,tab:studies}). With \SI{3}{dB} more
margin, one to four POGS match every observatory for all four orbits, including
Sentinel-1A, for which the whole grid now exceeds every observatory: the
frontier lies beyond the highest orbit of the study. With
\SI{6}{dB}, a single POGS matches every observatory for the ISS and SkySat-C1,
and one or two suffice for Flying Laptop and Sentinel-1A. The network gain
decreases slightly as the margin grows.

\subsection{Robustness}
\label{sec:results-robustness}

\Cref{tab:studies} gives the POGS needed, the network gain and the selection
bound in every study.

\emph{Weather model.} With GFS clouds the aggregate volumes are lower, but not
uniformly: the observatory volumes fall by \SIrange{3.4}{14.2}{\percent}, the
cells by a median of \SIrange{3.8}{5.1}{\percent} and the ten-station networks by only
\SIrange{0.6}{1.7}{\percent}, so the networks gain ground on the observatories.
The cell volumes of the two models correlate with coefficients of
\numrange{0.86}{0.94}, but the ten-station networks of the two models share only
one or two stations for each orbit. The volume hardly depends on which stations
are chosen: scheduled with the clouds of the other model, the networks selected
with one model collect \SIrange{93.4}{99.6}{\percent} of the volume of those
reselected with that model (two to ten POGS, both directions; \SI{91.1}{\percent}
for a single POGS), and in 20 of the 25
observatory cases that the reselected networks match within ten POGS they need
as many POGS.
With GFS the whole grid exceeds every
observatory for Flying Laptop and still none for Sentinel-1A, where it reaches
\SIrange{73}{81}{\percent} of the observatory volumes.
% source: real column of results/iberia_2024_gfs/tables/{observatories,iberia_25km}/annual_<sat>.csv against
% results/iberia_2024_ukmo/tables/{observatories,iberia_25km}/annual_<sat>.csv (GFS/UKMO - 1): observatories -3.4 to -14.2 %;
% per-cell change, median -3.8 to -5.1 %; Pearson correlation 0.863-0.940; ten stations (network_selection_swaps_<sat>.csv,
% n_stations 10) -0.6 to -1.7 %; common stations between swapped_stations (n_stations = 10) of both runs: 2, 2, 2, 1.

\emph{Cloud treatment.} The binary treatment changes the two classes
differently. With UKMO and the \SI{20}{\percent} threshold the observatory
volumes fall by \SIrange{16}{26}{\percent}, the best cell by
\SIrange{14}{21}{\percent} and the ten-station networks by only
\SIrange{3}{4}{\percent}; with the \SI{80}{\percent} threshold they rise by
\SIrange{15}{25}{\percent}, \SIrange{16}{22}{\percent} and
\SIrange{13}{14}{\percent}. For every satellite and both models the network gain
of the probabilistic treatment lies between those of the \SI{80}{\percent} and
\SI{50}{\percent} thresholds. The \SIlist{20;50}{\percent} thresholds,
which block the link under partial cover, thus credit diversity more than the
probabilistic reading. This suggests that a scheduler knowing which samples are
clear, rather than their probability, would credit it more as well
(\cref{sec:selection-volume}).

\emph{Haze layer.} With the extinction layer ending \SI{1}{km} above sea
level, the observatory volumes change by at most \SI{1.5}{\percent}, while with UKMO the
cells gain a median of \SIrange{9}{12}{\percent} and the ten-station networks
\SIrange{5}{8}{\percent}. For Flying Laptop ten POGS still match no observatory
with UKMO, although the whole grid now exceeds five of the six.
% source: configs/studies/iberia_2024_{ukmo,gfs}_haze_top_1km.yml (extinction layer_top_km_asl 1.0); configs/catalog.yml (Yebes alt 980 m).
% real column of results/iberia_2024_{ukmo,gfs}_haze_top_1km/tables/{observatories,iberia_25km}/annual_<sat>.csv against the
% base studies (ratio - 1): observatories UKMO 0.0-1.5 %, GFS 0.0-0.3 %; median cell UKMO 9.3-11.6 %; ten stations
% (network_selection_swaps_<sat>.csv, n_stations 10) UKMO +5.4 to +8.3 %; comparison_flying_laptop.csv of
% iberia_2024_ukmo_haze_top_1km: stations_to_match_swaps empty for all six.

\emph{Interannual transfer.} In 2023 the observatory volumes change by
\SI{-6}{\percent} to +\SI{13}{\percent} and the ten-station networks by
+\SI{1}{\percent} to +\SI{3}{\percent}; where ten POGS match the observatory in both years,
the POGS needed change by at most two stations.
The networks selected for 2024 remain nearly optimal in 2023. Scheduled with the
passes and clouds of 2023, the 2024 networks of one to ten POGS collect at least
\SI{94.0}{\percent} of the volume of the networks reselected for 2023, with both
weather models. The lowest value
belongs to a single POGS, the best cell of 2024; from two POGS
on, the 2024 networks keep \SIrange{95.8}{100}{\percent}. In every observatory--satellite case that
ten POGS match in 2023, the 2024 networks need as many POGS as the reselected
ones, and no other case becomes matched.

\emph{Frontier across studies.} Sentinel-1A stays out of reach in all twelve
studies at the reference margin: in each of the 72 observatory cases the whole
grid collects less than the observatory, by \SI{0.24}{Tbit/yr} in the closest
one (Javalambre, GFS, \SI{20}{\percent} threshold). Flying Laptop stays at the
frontier in every study except GFS with the \SI{20}{\percent} threshold, where
five to ten POGS match every observatory and the frontier moves to Sentinel-1A;
with UKMO and the \SI{80}{\percent} threshold, as in UKMO 2023, not
even the whole grid matches any observatory for Flying Laptop.

\subsection{Selection Quality}
\label{sec:results-quality}

Over the 56 cases of the twelve robustness and two margin studies (four satellites each), the swap
search reaches the exhaustive two-station optimum in 50 and misses it by at most
\SI{0.63}{\percent} in the other six. Greedy selection alone falls up to
\SI{8.4}{\percent} short of the pair optimum, and in the base study it would
need one more station only for Montsec with the ISS. For ten stations the
bound~\eqref{eq:grid-bound} lies between \SI{5.2}{\percent} and
\SI{16.1}{\percent} over all studies (\cref{tab:studies}).
% source: results/iberia_2024_ukmo/tables/iberia_25km/comparison_iss.csv (stations_to_match_greedy 4, swaps 3 for Montsec_OAdM;
% all other base rows equal).

The selected networks spread over the peninsula rather than cluster in the
region of the best cells (\cref{fig:selected-networks}). For the ISS, greedy
selection keeps the best single cell, in the north-east, in every network,
whereas the swaps replace it at every size from two to ten stations; at ten
stations the two networks differ in a single station.
% source: results/iberia_2024_ukmo/tables/iberia_25km/network_selection_iss.csv (stations) and
% network_selection_swaps_iss.csv (swapped_stations): best cell g4136n00214e in every greedy network, in no swap
% network for k = 2-10; stations differing at k = 10: 1.
In the base study the optimal pair of every orbit
joins a cell in the north-east with one in the south or west,
\SIrange{771}{1023}{km} apart, and never contains the best single cell; in the
ten-station networks the median distance between stations is
\SIrange{615}{670}{km}.

% source: exact_stations of results/iberia_2024_ukmo/tables/iberia_25km/network_selection_exact_<sat>.csv
% (ISS g3669n00274w + g4214n00282e; SkySat-C1 g3708n00809w + g4156n00231e; Flying Laptop g3981n00737w + g4136n00214e;
% Sentinel-1A g3708n00780w + g4136n00214e; ranks of the best cells 5-279 in annual_<sat>.csv), great-circle distances from
% the decoded cell coordinates 771, 1023, 821, 979 km; swapped_stations (n_stations = 10) of network_selection_swaps_<sat>.csv:
% median pairwise distance 670, 646, 615, 644 km.

%% file: sections/discussion.tex
\section{Discussion}
\label{sec:discussion}

\subsection{Link Margin, Slant Range and the Frontier}
\label{sec:discussion-mechanism}
The volume of a pass is set by the part of it in which the link margin is positive, not by how much power the aperture collects (\cref{sec:model-link}).
Two terms of~\eqref{eq:received-power} set that part: the receive gain $G_\mathrm{R}$ and the free-space loss $L_\mathrm{fs}$.
At low elevation two smaller ones add to them: scintillation, which aperture averaging nearly removes for the \SI{1}{m} aperture but not for the \SI{0.28}{m} one~\eqref{eq:scintillation}, and the extinction of the haze layer, which grows as $1/\sin\varepsilon$.
The receive gain of the \SI{1}{m} aperture exceeds that of the \SI{0.28}{m} one by \SI{11.3}{dB}, of which \SI{11.1}{dB} come from the ratio of diameters, $20\log_{10}(1/0.279)$, and the rest from the smaller obscuration.
% source: G_R = 10 log10[(pi D/lambda)^2 (1 - eps^2)] with D = 1.0 / 0.279 m and eps = 0.25 / 0.34 (configs/model.yml, ground_optics): 125.856 - 114.515 = 11.34 dB; 20 log10(1/0.279) = 11.09 dB
The free-space loss grows as $20\log_{10}d$ with the slant range $d$, which from zenith to the \ang{10} mask adds \SI{11.0}{dB} for the ISS and \SI{9.8}{dB} for Sentinel-1A.
% source: spherical-Earth slant range d = sqrt((Re+h)^2 - (Re cos e)^2) - Re sin e, Re = 6371 km, h = 417 km (ISS) and 696 km (Sentinel-1A) from tab:satellites: d(10 deg)/d(90 deg) = 1484/417 = 3.56 (11.03 dB) and 2146/696 = 3.08 (9.78 dB)
The aperture advantage thus covers the range swing of a whole pass, which is why the observatories close the link at every elevation and lose mainly to clouds, and why adding margin leaves their volumes practically unchanged (\cref{fig:link-closure,sec:results-margin}).
The same surplus would let a \SI{0.7}{m} telescope at the observatories still close the link at almost every elevation: it would lose about \SI{3.1}{dB} of receive gain and at most about \SI{0.3}{dB} to the weaker aperture averaging at the mask, less than the \SI{3.9}{dB} that \SI{90}{\percent} of the samples of every observatory at \SIrange{10}{20}{\degree} exceed.
% source: 10th percentile of the margin at 10-20 deg, results/iberia_2024_ukmo/tables/observatories/margin_<sat>.csv: min 3.86 dB
% (Sierra Nevada, Sentinel-1A); scintillation penalty 10 log10(e^{sigma_I^2/2}) at 10 deg from eq. (3) with the moments of the
% HV profile: 1 m 0.11/0.15/0.22 dB, 0.7 m 0.24/0.32/0.47 dB for 10 m winds of 0/4/10 m/s.
% source: 20 log10(1/0.7) = 3.10 dB; results/iberia_2024_ukmo/tables/observatories/margin_<sat>.csv: median at 10-20 deg
% >= 6.17 dB (Sentinel-1A), 10th percentile >= 3.86 dB, so a 0.7 m aperture keeps a median >= 3.1 dB and a 10th
% percentile >= 0.8 dB there.

The small aperture, by contrast, has a negative margin near the mask and a positive one only above \SIrange{20}{30}{\degree} (\cref{sec:results-orbit}), so its closed time follows the range.
At a given elevation the range grows with orbital altitude, and the free-space loss of Sentinel-1A exceeds that of the ISS by \SI{3.2}{dB} at the mask and about \SI{4.5}{dB} at zenith.
% source: same formula: 20 log10(d_S1A/d_ISS) = 20 log10(2146/1484) = 3.20 dB at 10 deg and 20 log10(696/417) = 4.45 dB at 90 deg
The orbits also differ in local time (\cref{tab:satellites}): the ISS passes at every hour, whereas Sentinel-1A crosses the peninsula near dawn and dusk, so clouds and sky background could in principle order the orbits as well.
Three results point to the range instead.
First, the observatories close the link during nearly the same fraction of the pass time for all four orbits (\cref{sec:results-orbit}), so clouds and background weigh alike on them.
Second, the margin studies show that the range difference sets the frontier: with \SI{3}{dB} more margin the POGS close the passes of Sentinel-1A for about as large a fraction of the time as they close those of the ISS in the base study (\cref{sec:results-orbit,sec:results-margin}), and a few POGS then match every observatory for all four orbits (\cref{tab:studies}).
Third, Flying Laptop and Sentinel-1A are both dawn--dusk orbits (\cref{tab:satellites}) and cross the peninsula at similar local times, yet the POGS close the link a third less often for Sentinel-1A (\cref{sec:results-orbit}), a difference consistent with the \SI{1.1}{dB} more free-space loss at the mask, and \SI{1.6}{dB} at zenith, of the roughly \SI{115}{km} higher orbit of Sentinel-1A.
% source: spherical Earth, Re = 6371 km, h = 580 km (Flying Laptop) and 696 km (Sentinel-1A): 20 log10(2146/1888) = 1.12 dB at 10 deg
% (1.07-1.18 dB for h = 585-575 km) and 20 log10(696/580) = 1.58 dB at 90 deg.
The position of the frontier is therefore set by the link margin of the small aperture at the slant ranges of the low part of the passes, not by the orbit as such: site diversity makes up for the smaller aperture while that margin is positive over most of each pass, and fails once it is negative over a large part of it.
With \SI{6}{dB} more margin, the POGS close the link during \SIrange{40}{46}{\percent} of their pass time, not far from the \SIrange{51}{55}{\percent} of the observatories (\cref{sec:results-margin}).
The comparison then reduces to the cloud climate of the sites, and the two weather models disagree more on that of the observatories than on that of the cells (\cref{sec:results-robustness}); in that regime the result describes the model clouds rather than the terminals.

Site diversity acts mainly on the clouds, and recovers only a small part of the range.
A network offers the satellite more stations under a clear sky, which is why ten POGS multiply the volume of one by a similar factor for every orbit, but every added POGS closes the same part of each of its passes.
The small part of the range that diversity recovers is geometric: distant stations see the same pass at different elevations and the schedule can serve it from the highest.
This geometric recovery presumably shrinks when added margin makes the low passes usable everywhere, which would explain why the network gain falls slightly in the margin studies (\cref{tab:studies}); in the base study it is not enough for Sentinel-1A even with a station in every cell (\cref{tab:stations-needed}).

Every terminal parameter in~\eqref{eq:received-power} moves the frontier through the margin, so the margin studies (\cref{sec:model-variants}) apply to all of them.
% source: configs/studies/iberia_2024_ukmo_margin3db.yml and iberia_2024_ukmo_margin6db.yml (model_overrides transmitter.tx_power_dbm 33.0 and 36.0; base 30.0 in configs/model.yml)
% source: tab:link-parameters (TX pointing 3.01 dB); src/link_budget/link/terminals/transmitter.py (static_pointing_loss_db = 3.0103 dB for 500 urad and 1 mrad)
Because the observatories do not use the added margin, the same studies also describe, to first order, POGS of about \SIlist{0.39;0.56}{m}, neglecting the changes in aperture averaging and background light.
% source: G_R scales as 20 log10 D at equal obscuration ratio: 0.279 m x 10^(3/20) = 0.394 m, 0.279 m x 10^(6/20) = 0.557 m
% source: Gaussian far field of src/link_budget/link/terminals/transmitter.py: G_T = 10 log10(16 ln2 / theta^2), static loss (10/ln10) 4 ln2 b^2/theta^2; with b = 500 urad the optimum is theta = 2 sqrt(ln2) b = 0.833 mrad, a net gain of +0.26 dB over theta = 1 mrad (theta = 0.5 mrad would lose 12.04 dB to the bias)

\subsection{Implications for Ground-Segment Design}
\label{sec:discussion-design}
The first quantity to compute when choosing between one large and many small apertures is therefore the margin of the small aperture at long slant range for the highest orbit to be served, before the cloud statistics of the region.
Where that margin is ample, a few well-placed POGS collect the annual volume of an observatory, and the choice rests on what this study does not model: cost, operation and the possibility of growing the network one station at a time.
Where it is short, the network curve flattens below the observatory volume, and the remedy is aperture or a few decibels on the space terminal, such as the removal of the pointing bias, which achieve what no number of POGS achieves; terminal and ground segment are best dimensioned together.
An observatory, whose closed fraction hardly depends on the orbit, is also the more robust choice when the orbits or terminals to be served are not known in advance.

\subsection{Limitations}
\label{sec:discussion-limitations}
\begin{itemize}
  \item \emph{Clouds.} The cover is hourly and averaged over a model cell and over the whole column (\cref{sec:model-weather}); near the mask, the line of sight meets a cloud \SI{2}{km} above the station about \SI{11}{km} away, in a neighbouring cell. We found no published validation of UKMO or GFS cloud cover over Iberia; the closest support is the Belgian comparison of WRF simulations with a year of measurements (\cref{sec:related-diversity}).
  \item \emph{Meaning of the network volume.} A single observatory uses all its passes and needs no scheduling, so the advance knowledge of the model clouds (\cref{sec:selection-volume}) benefits only the networks, and a real scheduler must rely on forecasts, whose errors lead to suboptimal decisions~\cite{Polnik2021}.
  \item \emph{Fixed rate.} An adaptive rate would let the observatory turn the \SI{11.3}{dB} it receives above a POGS on the same line of sight into rate on almost every sample, while the POGS would gain low-elevation time at a lower rate; we expect it to widen the gap in favour of the observatory. Volumes are gross: with this sensitivity, an outer code such as RS(255,223) takes the uncoded BER of $10^{-3}$ to practically error-free decoding~\cite{Giggenbach2023}, so it would reduce the volumes of both classes by its rate without changing the threshold.
  \item \emph{Channel.} The generic ITU-R turbulence profile~\cite{ITU2015P1621} is applied above local ground at every site, without a site-specific profile. The excess of the modelled fading margin over the measurement of~\cite{Moll2022} is largest near the mask (\cref{sec:model-link}), whereas the margin studies add the same step at every elevation, so they bracket the excess near the mask and overstate it above.
  \item \emph{Period.} Two years cannot capture interannual variability, for which network studies use five to twenty years of cloud data~\cite{Fuchs2015,Fuchs2017,Capelle2019}. The 2023 transfer shows that the selection is stable between years, not that the volumes represent the climate.
  \item \emph{Network model.} Each network serves one satellite with whole, non-overlapping passes, without handover and without the onboard memory and data flow that other studies model~\cite{Capelle2019,Fuchs2017}, and is selected for that orbit alone; a network shared by several satellites would place its stations differently.
  \item \emph{Cost and portability.} Neither is modelled: each POGS occupies one fixed site for the whole year, so equal annual volume implies neither an equivalent architecture nor an equal cost per bit, and says nothing about the relocation towards clear skies that transportable stations allow.
\end{itemize}

%% file: sections/conclusion.tex
\section{Conclusion}
\label{sec:conclusion}
How many \SI{0.28}{m} POGS match the annual volume of a \SI{1}{m} observatory OGS is governed by the link margin of the small aperture at long slant range.
The \SI{1}{m} aperture closes the link at every elevation and loses mainly to clouds, whereas the \SI{0.28}{m} aperture loses the low-elevation part of the passes, more of it the higher the orbit, and site diversity compensates for clouds but recovers little of the range.
With the reference terminal, two to five POGS match each observatory for the ISS and SkySat-C1, Flying Laptop marks the frontier over the peninsula, and for Sentinel-1A not even a POGS in every cell matches an observatory.
With \SI{3}{dB} more margin on every station, one to four POGS match the observatories for all four orbits, so the frontier moves beyond Sentinel-1A; terminal parameters that set the margin, such as the transmitter pointing bias, move the frontier further than adding sites does.

This answer holds across twelve robustness studies that vary the weather model, the cloud treatment, the haze layer and the year, except that in one of them ten POGS also match the observatories for Flying Laptop; the networks selected for 2024 keep at least \SI{94}{\percent} of the volume of the networks reselected for 2023.
The selection reaches the exhaustive optimum for pairs in 50 of 56 cases and misses it by at most \SI{0.63}{\percent} in the others; for ten stations the gap is only bounded, so the counts near the frontier may be slightly pessimistic, whereas the Sentinel-1A result rests on the whole grid and does not depend on the selection.
Two caveats apply to all these numbers: the volumes are gross line bits, and the schedule knows the model clouds in advance, an advantage that only the networks use.

Future work will schedule under cloud forecasts, select networks shared by several satellites, use more years of cloud data, test the outage criterion, model the channel below the mask and include relocation and cost.

\section*{Data and Code Availability}
The simulation tool, the configurations of every study and the result tables from which the figures and tables of this paper are drawn are openly available at \url{https://github.com/davidfdezi/link-budget-tool}.

%% file: sections/appendix.tex
\section{NP-Hardness of the Station Selection}
\label{app:np-hardness}

\emph{Proposition.} Problem~\eqref{eq:selection-problem} is NP-hard, and no
polynomial-time algorithm approximates it within a factor $1-1/e+\varepsilon$,
for any $\varepsilon>0$, unless $\mathrm{P}=\mathrm{NP}$.

\begin{proof}
We reduce from maximum coverage: given a finite universe $U$, a family of
subsets $\{F_s\}_{s\in\mathcal{C}}$ of $U$ and an integer $k$, find
$S\subseteq\mathcal{C}$ with $|S|=k$ that maximises
$\bigl|\bigcup_{s\in S}F_s\bigr|$. Number the elements of $U$ as
$u=1,\dots,|U|$ and build an instance of~\eqref{eq:selection-problem} with
candidate sites $\mathcal{C}$: site $s$ receives, for every $u\in F_s$, one pass
on the interval $[u,u+1)$ with volume $w=1$. The construction has
$\sum_s|F_s|$ passes and takes polynomial time.

Passes in the same slot $u$ are identical intervals and overlap, so a feasible
schedule contains at most one of them; passes in different slots are disjoint,
since half-open intervals that only touch do not overlap. For any $S$, the best
schedule therefore takes exactly one pass in each slot that some $s\in S$
covers, and
\begin{equation*}
  V(S)=\Bigl|\bigcup_{s\in S}F_s\Bigr|.
\end{equation*}
The two problems have the same feasible sets $S$ with the same objective values,
so an exact or $\alpha$-approximate algorithm for~\eqref{eq:selection-problem}
is one for maximum coverage. Maximum coverage is NP-hard, since set cover, which
is NP-complete~\cite{Karp1972}, asks whether the optimum equals $|U|$; and it
cannot be approximated within $1-1/e+\varepsilon$ unless
$\mathrm{P}=\mathrm{NP}$~\cite{Feige1998}. Both statements carry over
to~\eqref{eq:selection-problem}.
\end{proof}

The proposition is a worst-case statement about the combinatorial problem:
orbital geometry generates only some of these instances, and the instances of
this study are not shown to be hard. It explains why no exact method is used for
networks larger than pairs and why the selection is checked as described in
\cref{sec:selection-validation}.